\RequirePackage{fix-cm}
\documentclass[fleqn,usenatbib]{mnras}

\usepackage[T1]{fontenc}
\usepackage{newtxtext,newtxmath}
\usepackage{amsmath}
\usepackage{graphicx}
\usepackage{placeins}
\usepackage{stfloats}
\usepackage{float}
\usepackage{hypcap}
\newif\ifwebversion
\makeatletter
\ifdefined\hc@org@caption
  \renewcommand{\caption}{\H@refstepcounter\@captype\@dblarg{\@caption\@captype}}
\else
  \webversiontrue
  \usepackage[magnify=3,zoomout=3]{latexml}
\fi
\makeatother
\newcommand{\webfigure}[3]{\ifwebversion\IfFileExists{#1}{#2}{#3}\else#3\fi}
\usepackage{color}
\usepackage{booktabs}
\usepackage{url}
\usepackage{lastpage}
\usepackage{ulem}

\let\oldAA\AA
\renewcommand{\AA}{\text{\normalfont\oldAA}}

\newcommand{\bitem}{\begin{itemize}}
\newcommand{\eitem}{\end{itemize}}
\newcommand{\beq}{\begin{equation}}
\newcommand{\eeq}{\end{equation}}

\title[Transformer-based halo catalogue emulator]{A fast and accurate generator of high-resolution halo catalogues across cosmologies}

\author[Y. Zhang et al.]{Yao Zhang$^{1,2}$\thanks{\protect\hypertarget{Hfootnote.1}{}Corresponding author. E-mail: \href{mailto:zhangyao22@mails.tsinghua.edu.cn}{zhangyao22@mails.tsinghua.edu.cn}}, Shivam Pandey$^{3}$, Matthew Ho$^{4}$, Francisco Villaescusa-Navarro$^{5,6}$,
\newauthor Benjamin D. Wandelt$^{2,7}$
\\$^{1}$ Department of Astronomy, Tsinghua University, Beijing 100084, China
\\$^{2}$ {Department of Physics and Astronomy}, Johns Hopkins University, Baltimore, MD 21218, USA 
\\$^{3}$ Department of Astronomy/Steward Observatory, University of Arizona, Tucson, AZ 85721, USA
\\$^{4}$ School of Natural Sciences, Institute for Advanced Study, 1 Einstein Drive, Princeton, NJ 08540, USA
\\$^{5}$ Center for Computational Astrophysics, Flatiron Institute, New York, NY 10010, USA
\\$^{6}$ Department of Astrophysical Sciences, Princeton University, Princeton, NJ 08544, USA
\\$^{7}$ {Department of Applied Mathematics and Statistics}, Johns Hopkins University, Baltimore, MD 21218, USA
}

\date{}
\pubyear{2026}

\begin{document}
\label{firstpage}
\pagerange{\pageref{firstpage}--\pageref{LastPage}}
\maketitle

\begin{abstract}
We present a transformer-based emulator that maps 3D low-resolution dark matter fields generated via computationally efficient Particle-Mesh simulations to phase-matched high-resolution catalogues of haloes with $M > 5\times 10^{12}\,h^{-1}\,\mathrm{M}_{\odot}$, predicting the 3D positions, velocities, masses, and concentrations of individual haloes. The halo power spectrum monopole residuals remain within 5~per cent up to $k = 0.6\,h\,\mathrm{Mpc}^{-1}$ for $\Omega_{\rm m}\gtrsim0.2$ and within 10~per cent across all test cosmologies, and galaxy catalogues built with a halo occupation distribution (HOD) model show comparable agreement across a broad range of cosmological and HOD parameters. Validation against full $N$-body simulations via simulation-based inference using galaxy power spectrum multipoles, bispectrum and wavelet scattering transform suggests that our model yields unbiased cosmological parameter constraints, with training and testing restricted to narrower ranges of \(\Omega_{\rm m}\) and \(\sigma_8\) when wavelet coefficients are included. The framework supports parallel generation across multiple GPUs and application to larger volumes. Once trained, halo catalogue generation takes 5~min on one GPU for a $(1\,h^{-1}\,\mathrm{Gpc})^3$ volume and scales to $(3\,h^{-1}\,\mathrm{Gpc})^3$ at a cost of 2.5 GPU-hours, compared with 5,000 and 150,000 CPU core-hours for the corresponding $N$-body simulations. Analysis of learned embeddings and attention patterns provides insight into how the model represents halo properties and learns the correlations among them and their dependence on the surrounding matter field.
\end{abstract}


\section{Introduction}

Cosmological inference from large-scale structure relies on forward models that connect cosmological and astrophysical parameters to observable galaxy distributions. Extracting the full information content of large-scale structure, particularly on non-linear scales, requires accurate predictions of non-linear gravitational evolution and the resulting distribution of dark matter haloes and galaxies. High-resolution $N$-body simulations provide the most accurate numerical description of non-linear structure formation, but their computational cost increases steeply with both simulation volume and mass resolution. Current and future surveys such as the Dark Energy Spectroscopic Instrument (DESI; \citealp{2024AJ....167...62D}) require simulations that are simultaneously large enough to capture survey-scale modes and sufficiently resolved to identify the low-mass haloes hosting observed galaxies. Moreover, simulation-based inference (SBI) generally requires large ensembles of simulations spanning cosmological parameters and initial conditions \citep{2019MNRAS.488.4440A,2023PNAS..1201881012H,2023JCAP...04..010H}, making the direct use of high-resolution $N$-body simulations computationally prohibitive. Approximate particle-mesh (PM) methods, such as FastPM \citep{2016MNRAS.463.2273F}, substantially reduce this cost, but their limited force and mass resolution suppress small-scale structure and lead to incomplete halo populations \citep*{2024MNRAS.531.4944W}.

Machine-learning methods have therefore been developed to replace expensive simulation steps with learned mappings from inexpensive inputs. Existing approaches can be grouped by the object they produce: (i) continuous dark-matter fields or particle displacements, (ii) gridded halo or galaxy fields, (iii) halo abundances and properties within voxels, and (iv) individual haloes or galaxies represented as point clouds.

The first class reconstructs the dark-matter distribution itself. Super-resolution models generate high-resolution particle displacements, velocities, or density fields from low-resolution simulations, using adversarial networks (\citealp{2020MNRAS.495.4227K,2021PNAS..11822038L,2021MNRAS.507.1021N,2024MNRAS.528..281Z,2025OJAp....8E..13Z}; \citealp*{2026arXiv260509004F}) or diffusion models (\citealp*{2024OJAp....7E.104S}; \citealp{2024PhRvD.109l3536R}). Field-level emulators map linear initial conditions to the non-linear displacement and velocity fields of $N$-body simulations \citep{2019PNAS..11613825H,2023ApJ...952..145J,2025JCAP...03..072J}. These models reproduce non-linear matter statistics and, in some cases, generalize across cosmology and redshift. Their outputs, however, remain dark-matter fields or particle realizations, so constructing a halo catalogue still requires a halo finder applied to the emulated particles. Moreover, accurate matter statistics do not guarantee accurate halo statistics: for example, \citet{2023ApJ...952..145J} reproduce the matter transfer function at the per cent level up to $k\sim1\,h\,\mathrm{Mpc}^{-1}$, yet find low-mass haloes overabundant by 10--20~per cent. Halo abundances, positions, velocities, and internal properties must therefore be validated separately.

A second class bypasses the halo finder by predicting tracer fields directly on a grid. Neural networks map the matter density to halo masks and halo mass fields \citep*{2018JCAP...10..028M}, to halo counts in mass bins \citep*{2019PhRvD.100d3515K}, to galaxy count fields from hydrodynamical simulations \citep{2019arXiv190205965Z,2019arXiv191007813Y}, and to stellar-mass fields \citep{2020arXiv201200186K}. Generative versions use score-based and diffusion models to produce stochastic galaxy fields across cosmological and astrophysical parameters (\citealp{2024arXiv240800839B}; \citealp*{2024arXiv241205131S}), while Lagrangian Deep Learning learns effective displacement layers with only $\sim10$ parameters to produce stellar-mass and baryonic maps (\citealp{2021PNAS..11820324D}; \citealp*{2025MNRAS.541..166R}). In all of these approaches, spatial information is limited to the adopted grid resolution, and individual objects and their correlated properties are not represented.

A third class keeps the voxel as the spatial unit but models the population of haloes within each voxel. \citet{2020MNRAS.494...50C} learn a halo mass distribution function conditioned on the local density within a Bayesian forward model, and PineTree samples halo counts and masses per voxel using a physically constrained network with only tens of parameters \citep*{2024A&A...690A.236D}. Conditional normalizing flows have been used to emulate the halo mass function of sub-volumes as a function of their overdensity and cosmology \citep{2026arXiv260417981L}. Creating Haloes with Auto-Regressive Multi-stage networks (CHARM) uses stacks of autoregressive neural spline flows to predict halo masses and velocities from low-resolution PM density and velocity fields, alongside a model for halo counts, across a broad cosmological parameter space \citep{2025PhRvD.112j3503P}. It demonstrates unbiased simulation-based cosmological inference, but its spatial representation is tied to approximately $8\,h^{-1}\,\mathrm{Mpc}$ voxels, with power-spectrum validation extending to $k=0.32\,h\,\mathrm{Mpc}^{-1}$. In such models, haloes within a voxel share its position, so clustering below the voxel scale is not resolved.

A fourth class represents catalogues directly through individual object coordinates and attributes. \citet{2024PhRvD.109l3531C} developed a point-cloud diffusion model for halo positions, velocities, and masses conditioned on cosmological parameters, enabling catalogue generation without voxelization. Their demonstration uses the 5,000 most massive haloes per simulation and conditions on cosmology rather than on a specific realization of the matter field. Equivariant score-based models extend this approach to full catalogues of up to $\sim$600,000 halo positions \citep{2025arXiv250816990O}, but underestimate long-range correlations. Generative cOnditional Transformer for Halo's Auto-regressive Modeling (GOTHAM) autoregressively generates halo positions and masses conditioned on PM density fields, reproducing small-scale clustering at a fixed cosmology for relatively massive haloes \citep{2024arXiv240911401P}. Galactification extends transformer-based generation to galaxy positions, velocities, stellar masses, and photometric properties across varying cosmological and astrophysical parameters, but is trained on $25\,h^{-1}\,\mathrm{Mpc}$ simulation volumes and requires $N$-body inputs \citep{2025arXiv251108438P}. Most recently, conditional point-cloud diffusion has been used to generate star-forming galaxies directly from dark-matter density patches at a single cosmology and redshift \citep*{2026arXiv260719808M}.

Together, these approaches trace a progression from voxelized fields to discrete catalogues that allow more flexible processing of individual objects, but none yet combines cosmology dependence, scalability to gigaparsec volumes, the high spatial and mass resolution required for cosmological inference, and accurately correlated halo or galaxy properties. These requirements motivate the survey-scale forward model developed in this work.

Here we substantially augment the GOTHAM architecture to generate lower-mass haloes ($M_{200\mathrm{c}}>5\times10^{12}\,h^{-1}\,\mathrm{M}_{\odot}$) and generalize across a broad cosmological parameter space. Conditioned on PM dark matter fields and cosmological parameters, the emulator jointly generates halo positions, velocities, masses, and concentrations as a point cloud. Once trained, the emulator generates halo catalogues that can be populated using flexible galaxy–halo connection models, enabling rapid forward modelling with straightforward parallelization across multiple GPUs and scalability to the large volumes probed by ongoing and future surveys. The emulated halo power spectrum monopole agrees with Quijote to within 5~per cent up to $k=0.6\,h\,\mathrm{Mpc}^{-1}$ for $\Omega_{\rm m}\gtrsim0.2$, simulation-based inference trained on emulated galaxy catalogues recovers $\Omega_{\rm m}$ and $\sigma_8$ from Quijote catalogues without measurable bias, and generating a $(1\,h^{-1}\,\mathrm{Gpc})^3$ catalogue takes about 5~min on a single GPU.

The remainder of this paper is organized as follows. Section~\ref{sec:data} describes the halo catalogues and dark matter fields used for training. Section~\ref{sec:methods} presents the transformer-based emulator and its catalogue-generation procedure. Section~\ref{sec:diagnostics} introduces the diagnostics, galaxy-population model, and simulation-based inference setup. Section~\ref{sec:evaluations} evaluates the accuracy of the generated halo and galaxy catalogues, while Section~\ref{sec:inference_results} assesses their performance in cosmological parameter inference. Section~\ref{sec:interpret} examines the interpretability of the model. We summarize our main conclusions, and discuss the scalability and future developments in Section~\ref{sec:discussion}.

\section{Dataset}
\label{sec:data}

\subsection{Target halo catalogues}
\label{sec:Target halo catalogs}

The halo catalogues used for training are constructed from the public high-resolution $\Lambda\mathrm{CDM}$ Latin-hypercube (LH) simulations of the Quijote suite~\citep{2020ApJS..250....2V}. The LH set consists of 2,000 $N$-body simulations performed with the GADGET-III code~\citep{Springel2005}, each containing $1024^3$ cold dark matter particles in a periodic volume of $1\,(h^{-1}\,\mathrm{Gpc})^3$. In these simulations, five cosmological parameters are varied over broad uniform priors: $\Omega_{\mathrm{m}}\sim\mathcal{U}(0.1,0.5)$, $\Omega_{\mathrm{b}}\sim\mathcal{U}(0.03,0.07)$, $h\sim\mathcal{U}(0.5,0.9)$, $n_{\mathrm{s}}\sim\mathcal{U}(0.8,1.2)$, and $\sigma_8\sim\mathcal{U}(0.6,1.0)$. This broad parameter space enables the model to learn the dependence of halo distributions on cosmology and, ultimately, facilitates cosmological parameter inference. In this work, we focus on generating ROCKSTAR~\citep*{2013ApJ...762..109B} halo catalogues with masses $M_{200\mathrm{c}}>5\times10^{12}\,h^{-1}\,\mathrm{M}_{\odot}$ at $z=0.5$.

Depending on the cosmological parameters, each simulation contains approximately $10^5$--$10^6$ haloes above the adopted mass threshold. Processing the full simulation volume simultaneously is computationally prohibitive for the transformer architecture because of GPU memory constraints. We therefore divide each $1\,(h^{-1}\,\mathrm{Gpc})^3$ simulation volume into $64^3$ cubic sub-boxes, each with side length $L_{\mathrm{sub}}=15.6\,h^{-1}\,\mathrm{Mpc}$. The model generates haloes independently within each sub-box. To account for the influence of the environment outside the sub-box, the input dark matter fields include information beyond the individual sub-box, as described below.

Because only 12 out of $2000\times64^3$ sub-boxes contain more than 36 haloes, we set the maximum number of haloes generated in each sub-box to 36. Conditional on the dark matter fields and the haloes generated previously, the model autoregressively predicts the 3D position, 3D velocity, mass, and concentration of each halo in descending order of halo mass. Although these halo properties are continuous variables, the transformer formulates their prediction as a classification problem. We therefore discretize, or tokenize, each halo property into a finite set of integer-valued bins. The three components of the halo position are mapped to integers from 0 to 39, corresponding to 40 spatial bins with width of $0.39\,h^{-1}\,\mathrm{Mpc}$. The logarithm of the halo mass, the three components of the velocity, and the concentration are each mapped to integers from 0 to 131, corresponding to 132 bins per property. This corresponds to a relative difference of approximately 4 per cent between adjacent mass bins. For the halo positions, we adopt 40 bins per coordinate rather than 132, given the relatively coarse spatial resolution of the input dark matter fields ($\sim 2\,h^{-1}\,\mathrm{Mpc}$). At this input resolution, we neither expect nor require the model to predict halo positions with the precision implied by such a fine spatial binning. Each halo is represented by eight integer tokens: three for position, one for mass, three for velocity, and one for concentration. These eight tokens constitute a `halo word', which is learned and generated autoregressively by the transformer.

\subsection{Input dark matter fields}

We run PM simulations using DISCO-DJ~\citep{2026JCAP...06..033L} with the same initial conditions as the Quijote simulations. The initial conditions are generated with the second-order Lagrangian perturbation theory (2LPT) version of GenIC~\citep*{2006MNRAS.373..369C} at $z_{\mathrm{init}}=127$. We evolve $512^3$ dark matter particles using a $1024^3$ PM grid for force calculations, and save the density and three-dimensional velocity fields at $z=0.5$, $1.0$, and $2.0$ to provide information about the evolution of the dark matter field.

The input sub-box dark matter fields consist of 18 channels, each represented on an $8^3$ grid. At each redshift, we include the density field $\Delta=\rho/\bar{\rho}$ and its logarithmic transform $\ln(\Delta+1)$. At $z=0.5$ and $1.0$, we additionally include the velocity fields, $v_x$, $v_y$, and $v_z$, together with density fields on larger spatial scales to encode the surrounding environment. Specifically, $\Delta_{3\times L_{\mathrm{sub}}}$ and $\Delta_{5\times L_{\mathrm{sub}}}$ denote the density fields measured on cubic regions of side lengths $3L_{\mathrm{sub}}$ and $5L_{\mathrm{sub}}$, respectively, centred on the corresponding sub-box. The $z=2.0$ snapshot contributes two input channels, $\Delta$ and $\ln(\Delta+1)$, while each of the $z=0.5$ and $z=1.0$ snapshots contributes eight channels: $\Delta$, $\ln(\Delta+1)$, $\Delta_{3\times L_{\mathrm{sub}}}$, $\Delta_{5\times L_{\mathrm{sub}}}$, $\ln(\Delta_{3\times L_{\mathrm{sub}}}+1)$, $v_x$, $v_y$, and $v_z$. Preparing the input fields for the full $1\,(h^{-1}\,\mathrm{Gpc})^3$ volume takes approximately 80~s.

\section{Methodology}
\label{sec:methods}

\subsection{Architecture}
\begin{figure*}
\centering
\capstart
\includegraphics[width=0.95\textwidth]{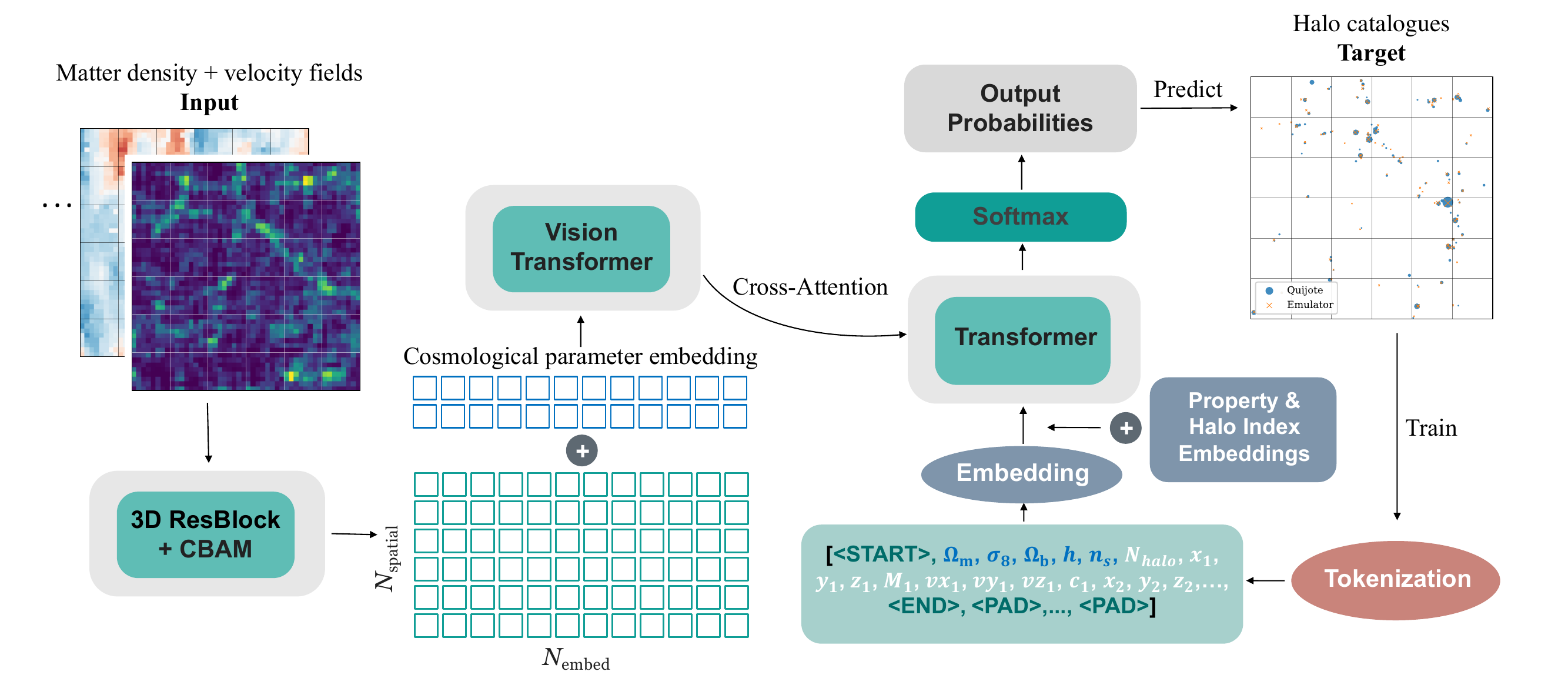}
\caption{Schematic of our encoder--decoder transformer architecture. The encoder processes the dark matter density and velocity fields with 3D convolutional residual blocks and a CBAM module, yielding $N_{\mathrm{spatial}}=64$ spatial tokens of dimension $N_{\mathrm{embed}}=384$ (teal). These are concatenated with embeddings of the five discretized cosmological parameters (blue) and passed through a Vision Transformer, whose output provides the key and value inputs to the decoder cross-attention layers. The target halo catalogue is tokenized into a sequence of a \texttt{START} token, the cosmological-parameter and $N_{\mathrm{halo}}$ tokens, and one eight-token halo word per halo (3D position, mass, 3D velocity, concentration), followed by \texttt{END} and \texttt{PAD} tokens. Learnable property- and halo-index embeddings encode each token's semantic role. The decoder predicts tokens autoregressively, with a softmax over the vocabulary giving the output probabilities from which halo catalogues are sampled. Upper right: Quijote haloes in blue, emulator haloes in orange.}
\label{fig:architecture}
\end{figure*}

Our model adopts an encoder-decoder transformer architecture inspired by~\citet{2024arXiv240911401P}, with modifications to condition halo generation on cosmology, as illustrated in Fig.~\ref{fig:architecture}. The encoder first processes the input dark matter fields with three-dimensional convolutional residual blocks equipped with a Convolutional Block Attention Module (CBAM;~\citealp{2018arXiv180706521W}). The convolutional layers extract local spatial features, while CBAM applies channel and spatial attention to enhance informative features. Specifically, channel attention computes the spatial mean and maximum of each feature channel and passes the resulting vectors through a shared multilayer perceptron to derive channel-specific weights. Spatial attention then computes the mean and maximum across the reweighted channels at each voxel and applies a three-dimensional convolution to the resulting two feature maps to derive spatially varying weights. The resulting feature representation is flattened into 64 spatial tokens, each with embedding dimension $N_{\mathrm{embed}}=384$. The five cosmological parameters are discretized into 132 bins and mapped to $N_{\mathrm{embed}}$-dimensional embeddings, which are concatenated with the spatial tokens. The combined representation is then processed by a Vision Transformer (ViT;~\citealp{2020arXiv201011929D}) with four layers and eight attention heads to capture long-range dependencies. The resulting features are provided as the key and value inputs to the decoder cross-attention layers.

The decoder generates the halo catalogue as an autoregressive sequence. The sequence starts with a $\texttt{START}$ token, followed by the five cosmological-parameter tokens and an $N_{\mathrm{halo}}$ token encoding the number of haloes within the sub-box, with $0\leq N_{\mathrm{halo}}\leq36$. Each halo is represented by a halo word, i.e., eight tokens corresponding to its 3D position, mass, 3D velocity, and concentration, as described in Section~\ref{sec:Target halo catalogs}. Ordering haloes by descending mass gives a deterministic sequence and is physically motivated, since massive haloes dominate structure formation within a sub-box. All tokens are mapped to a shared embedding space of dimension $N_{\mathrm{embed}}=384$. To distinguish tokens with different semantic roles, we introduce additional learnable embeddings that are added to the corresponding token embeddings before being input to the transformer. For each halo word, one learnable embedding encodes the property index ($1$--$8$), while another encodes the halo index within the sub-box ($1$--$N_{\mathrm{halo}}$). Similarly, six separate learnable embeddings are assigned to the five cosmological-parameter tokens and the $N_{\mathrm{halo}}$ token, allowing the transformer to distinguish their respective roles in the sequence. The sequence is terminated by an $\texttt{END}$ token after the final halo word and is padded with $\texttt{PAD}$ tokens to a fixed maximum sequence length of $N_{\mathrm{seq-dec}}
=1+5+1+8\times36+1=296$. The decoder consists of eight transformer blocks with 12 attention heads each.

\subsection{Training}
We train the model on four GH200 GPUs with a batch size of 800. The training is performed in three stages using 1,800 LH cosmologies for Stages 1 and 2, 90 cosmologies for Stage 3, 10 cosmologies for training diagnostics, and 100 cosmologies reserved for the final test. During training, we optimize the standard cross-entropy loss for next-token prediction. Every $N_{\mathrm{plot}}$ training steps, we additionally generate halo catalogues for the full simulation boxes of a set of diagnostic cosmologies and evaluate the halo mass function (HMF) and halo power spectrum against the corresponding ground-truth catalogues. The checkpoint with the smallest residuals in these statistics is selected for the subsequent training stage or final evaluation.

In Stage 1, we randomly select 20000 of the $64^3$ sub-boxes from each of the 1,800 training cosmologies, with high-density sub-boxes oversampled to improve the representation of rare, highly populated regions and massive haloes. The learning rate is linearly increased from zero to $10^{-4}$ over 2,000 warm-up steps and then cosine-decayed to $10^{-5}$. Every 1,000 steps, we generate full-box halo catalogues for four diagnostic cosmologies spanning different values of $\Omega_{\mathrm{m}}$ and evaluate their HMFs and power spectra. We use four rather than all 10 diagnostic cosmologies to reduce the computational cost, as full-box generation is substantially more expensive than training. The checkpoint with the best agreement with the ground truth is used to initialize Stage 2. 

Stage 2 uses the same training data as Stage 1 with a fixed learning rate of $2\times10^{-5}$. The same full-box diagnostics are performed every 200 steps. Stage 3 is initialized from the best Stage-2 checkpoint and uses 90 new cosmologies with all $64^3$ sub-boxes. The learning rate is fixed at $10^{-5}$, and diagnostics are performed every 50 steps. The checkpoint with the best agreement in the HMF and power spectrum is adopted as the final model for the tests presented in this work.

\raggedbottom
\subsection{Generation}
During generation, halo catalogues are generated independently and in parallel for each sub-box. The decoder is initialized with the $\texttt{START}$ token and the five cosmological parameter tokens, while the encoder receives the corresponding dark matter fields. The model then autoregressively predicts $N_{\mathrm{halo}}$ and the halo-property tokens until $\texttt{END}$ is generated. The predicted tokens are subsequently de-tokenized to obtain the halo positions, masses, velocities, and concentrations. A single GPU generates a full halo catalogue within a $(1\,h^{-1}\,\mathrm{Gpc})^3$ volume in 3--4~min, or about 5~min including the 80~s needed to prepare the input fields.

\section{Diagnostics and Inference Setup}
\label{sec:diagnostics}
We evaluate the emulator by comparing summary statistics of the emulator and Quijote halo catalogues, as well as galaxy catalogues obtained by applying a halo occupation distribution (HOD) model. We further perform SBI to assess whether the emulator yields unbiased cosmological constraints.

\subsection{Summary statistics}
\label{sec:summary_statistics}
\textbf{Power spectrum:} We use the public \texttt{Pylians} package~\citep{Pylians} to measure the redshift-space power spectrum multipoles $P_\ell(k)$ for $\ell=0,2,4$. Haloes or galaxies are assigned to a $512^3$ density grid using the nearest-grid-point (NGP) scheme. Redshift-space multipoles provide a more stringent test than the real-space power spectrum because pair separations along the line of sight depend on both halo positions and relative peculiar velocities.

\textbf{Bispectrum:} We use \texttt{Pylians} to measure the redshift-space bispectrum for isosceles triangles with $k\in\{0.08,0.16,0.32\}\,h\,\mathrm{Mpc}^{-1}$ and eight opening angles between the equal sides, spanning $0.1$--$3.04$ radians. We use a $256^3$ NGP density grid and calculate the bispectrum monopole $B_{\ell=0}$ and reduced bispectrum monopole $Q_{\ell=0}$, where
\begin{equation}\label{eq:reduced-bispectrum}
Q(k_1,k_2,k_3)=
\frac{B(k_1,k_2,k_3)}
{P(k_1)P(k_2)+P(k_1)P(k_3)+P(k_2)P(k_3)}.
\end{equation}

\textbf{Wavelets:}
We calculate the wavelet scattering transform (WST) following \citet{2024PhRvD.109h3535R} and use their public code\footnote{https://github.com/bregaldo/galactic\_wavelets}. We compute three sets of coefficients:
\begin{equation}\label{eq:wavelet-scattering}
\begin{aligned}
    S_0[p] &= \langle |F|^p \rangle, \\
    S_1[j,t,p] &= \langle |F * \psi_{j,t}|^p \rangle, \\
    S_2[j_1,t_1,j_2,t_2,p] &=
        \left\langle
        \bigl||F * \psi_{j_1,t_1}| * \psi_{j_2,t_2}\bigr|^p
        \right\rangle,
\end{aligned}
\end{equation}
where $F$ is the overdensity field on a $256^3$ grid, and $\psi_{j,t}$ is a family of oriented wavelets indexed by scale $j$ and orientation $t$. Each wavelet is obtained by dilating and rotating a mother wavelet $\psi$, which is localized in physical space and has a cut-off frequency that delimits its support in Fourier space for $k>2k_c$. We set the cutoff frequency to $k_c = k_\mathrm{Nyquist}\times3/4$, where $k_\mathrm{Nyquist}=0.8\,h\,\mathrm{Mpc}^{-1}$ is the Nyquist frequency of the grid. The dilation of $\psi$ concentrates around a characteristic wavenumber $k_j = k_c \cdot 2^{-j}$. We use $J = 6$ octaves and $Q = 1$ scale per octave, giving characteristic scales ranging from $k_{j=0}=0.6\,h\,\mathrm{Mpc}^{-1}$ to $k_{j=5}=0.019\,h\,\mathrm{Mpc}^{-1}$. To capture anisotropies induced by redshift-space distortions, we use oriented wavelets whose $L = 10$ orientation directions $t$ correspond to the vertices of a half-regular dodecahedron aligned with the line of sight. We compute coefficients for moments $p \in [1/2, 1, 2]$, yielding a total of $3 + 3 \times 6 \times 10 + 3 \times 15 \times 10 \times 10 = 4{,}683$ features, where the $S_2$ sum is restricted to pairs with $j_2 > j_1$. To reduce the input data dimensionality for SBI, we average the WST coefficients in equation~\eqref{eq:wavelet-scattering} over orientation bins prior to training. For $S_1$, we average over pairs of adjacent orientations, reducing $L=10$ to 5 angular bins per scale ($180 \to 90$ coefficients); for $S_2$, we marginalize entirely over the second wavelet's orientation $t_2$ ($4{,}500 \to 450$ coefficients). Together with $S_0$, this reduces the total feature dimension from $4{,}683$ to $543$.

\subsection{Galaxies}
\label{sec:galaxies}

Dark matter haloes are not directly observable, and therefore we construct galaxy catalogues to assess the performance of our model on observable quantities. We populate the halo catalogues using a 10-parameter halo occupation distribution (HOD) model motivated by \citet{2023JCAP...04..010H}. The model describes galaxy occupation as a function of halo mass and assembly history, with additional flexibility provided by parameters controlling halo concentration and velocity bias. Measuring redshift-space clustering in the resulting galaxy catalogues therefore tests the combined impact of errors in halo masses, concentrations, positions, and velocities. The 10 HOD parameters, their physical interpretations, and the adopted prior ranges are summarized in Table~\ref{tab:params}. We impose an informative prior on the characteristic mass scale,
$\log_{10} M_{\mathrm{min}} \sim \mathcal{N}(12.35,0.13)$. With these priors, the resulting galaxy catalogues have number densities ranging from $2.0\times10^{-5}$ to $4.2\times10^{-3}\,(h^{-1}\,\mathrm{Mpc})^{-3}$, with a median of $5.5\times10^{-4}\,(h^{-1}\,\mathrm{Mpc})^{-3}$. 

We construct galaxy catalogues from both the Quijote and emulator halo catalogues. 
We generate 4000 emulator halo catalogues in a volume of $1\,(h^{-1}\,\mathrm{Gpc})^3$, including 2000 catalogues with cosmologies from the Quijote LH suite and 2000 with new cosmologies drawn from the same LH prior distribution. We then draw 40000 sets of HOD parameters from the LH prior and populate the halo catalogues, generating 10 galaxy catalogues for each cosmology and producing 40000 emulator galaxy catalogues. The Quijote set contains 20000 galaxy catalogues, all of which are matched in cosmological and HOD parameters to 20000 of the emulator catalogues.

We use 39000 emulator galaxy catalogues for training and validation of the SBI pipeline, excluding the 100 reserved cosmologies (1000 catalogues) that are never used to train the emulator. The emulator catalogues associated with these reserved cosmologies are used for hyperparameter optimization and self-consistency tests, while the corresponding 1000 Quijote catalogues provide an independent test of the full inference pipeline, allowing us to assess whether a neural posterior estimator (NPE; Section~\ref{sec:inference}) trained on emulator-generated catalogues can recover unbiased cosmological parameters when applied to Quijote simulation catalogues.

\begin{table*}
\capstart
\centering
\caption{Halo occupation distribution parameters and their priors. Masses in logarithms are expressed in units of $h^{-1}\,\mathrm{M}_{\odot}$. $\mathcal{U}$ denotes a uniform prior and $\mathcal{N}$ a Gaussian prior truncated to the indicated interval.}
\label{tab:params}
\begin{tabular}{ccc}
\toprule
Parameter & Description & Prior \\
\midrule
$\log_{10} M_{\mathrm{min}}$ 
& characteristic mass scale for haloes to host a central galaxy 
& $\mathcal{N}(12.35,0.13)\ \text{over}\ [12,14]$ \\

$\sigma_{\log M}$ 
& scatter of halo mass at fixed galaxy luminosity 
& $\mathcal{U}(0.1,0.6)$ \\

$\log_{10} M_0$ 
& minimum halo mass for haloes to host a satellite galaxy 
& $\mathcal{U}(13,15)$ \\

$\log_{10} M_1$ 
& characteristic mass scale for haloes to host a satellite galaxy 
& $\mathcal{U}(13,15)$ \\

$\alpha$ 
& power-law index for the mass dependence of satellite occupation 
& $\mathcal{U}(0.0,1.5)$ \\

$A_{\mathrm{bias,cen}}$ 
& assembly bias of centrals
& $\mathcal{N}(0,0.2)\ \text{over}\ [-1,1]$ \\

$A_{\mathrm{bias,sat}}$ 
& assembly bias of satellites
& $\mathcal{N}(0,0.2)\ \text{over}\ [-1,1]$ \\

$\eta_{\mathrm{conc}}$ 
& concentration bias of satellites 
& $\mathcal{U}(0.2,2.0)$ \\

$\eta_{\mathrm{cen}}$ 
& velocity bias of centrals 
& $\mathcal{U}(0.0,0.7)$ \\

$\eta_{\mathrm{sat}}$ 
& velocity bias of satellites 
& $\mathcal{U}(0.2,2.0)$ \\

\bottomrule
\end{tabular}
\end{table*}

\subsection{Inference setup}
\label{sec:inference}
We use neural posterior estimation (NPE) to infer the posterior of cosmological parameters given the summary statistics of galaxies in redshift space. The NPE trains a normalizing flow $q_{\boldsymbol{\phi}}(\boldsymbol{\theta}\mid \boldsymbol{x})$ to learn the posterior $p(\boldsymbol{\theta}\mid \boldsymbol{x})$, where $\boldsymbol{\theta}$ denotes the cosmological parameters, $\boldsymbol{x}$ the data vector of summary statistics, and $\boldsymbol{\phi}$ the parameters of the normalizing flow and of the embedding network that compresses $\boldsymbol{x}$. The flow is trained to minimize the Kullback--Leibler (KL) divergence:
\begin{equation}\label{eq:npe-loss}
\mathcal{L}(\boldsymbol{\phi})=\mathrm{E}_{p(\boldsymbol{x})}\!\left[D_{\mathrm{KL}}\!\left(p(\boldsymbol{\theta}\mid\boldsymbol{x})\,\Vert\,q_{\boldsymbol{\phi}}(\boldsymbol{\theta}\mid\boldsymbol{x})\right)\right],
\end{equation}
so that minimizing the loss in equation~\eqref{eq:npe-loss} is equivalent to maximizing the training score,
\begin{equation}\label{eq:training-score}
    \mathcal{S}(\boldsymbol{\phi})=\sum_{j\in\mathrm{Train}}\log q_{\boldsymbol{\phi}}(\boldsymbol{\theta}_j\mid\boldsymbol{x}_j).
\end{equation}

We perform the inference with \textsc{ilias}\footnote{\url{https://github.com/maho3/ilias}}, which is built on the \textsc{ltu-ili} framework~\citep{2024OJAp....7E..54H}. It uses optuna \citep{2019arXiv190710902A} to find the optimal hyper-parameters of the embedding network and normalizing flow to maximize the training score in equation~\eqref{eq:training-score}. The embedding network is a fully connected network (FCN), and the flow model is a neural spline flow (NSF) \citep{2019arXiv190604032D}. The search space encompasses nine hyper-parameters spanning the NSF and FCN architecture, and the training procedure: the number of coupling transforms $n_\mathrm{transforms} \in [1, 5]$ and hidden layer width $n_\mathrm{hidden} \in [8, 32]$ of the flow; the depth $d_\mathrm{FCN} \in [0, 4]$ and width $w_\mathrm{FCN} \in [16, 64]$ of the FCN embedding; and the training hyperparameters batch size $\in \{32, 64, 128, 256, 512\}$, learning rate $\in [5\times10^{-6}, 10^{-3}]$, weight decay $\in [10^{-5}, 10^{-1}]$, learning rate decay factor $\in [0.1, 0.9]$, and patience $\in [5, 20]$ epochs. Log-uniform priors are used for all continuous parameters. Each trial trains a network on the training set with early stopping monitored on a validation set (10~per cent of training data), and is scored by the mean log-posterior probability evaluated on 500 held-out emulator catalogues. The top 10 trials are then retrained and assembled into a softmax-weighted ensemble posterior.

\flushbottom
\section{Halo and Galaxy catalogues}
\label{sec:evaluations}
\subsection{Visual comparison}
\begin{figure*}
    \centering
    \capstart
    \webfigure{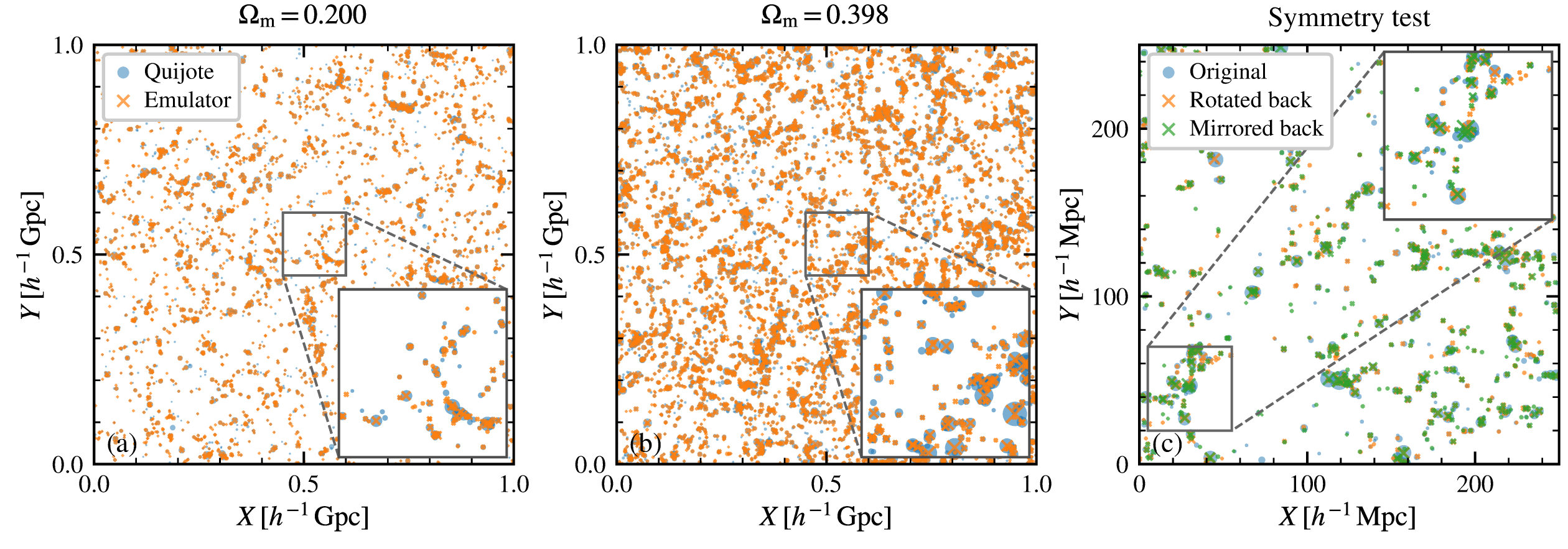}
        {\includegraphics[width=1.45\linewidth]{WebFigures/fig02.png}}
        {\includegraphics[width=1.0\textwidth]{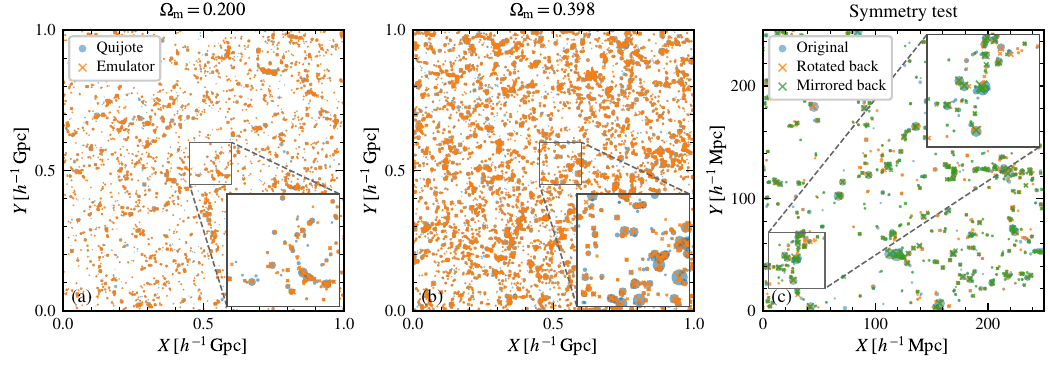}}
    \caption{The emulator reproduces the spatial clustering of Quijote haloes across cosmologies and respects rotational and reflection symmetries that the model does not enforce. Panels (a) and (b) show haloes in a $10\,h^{-1}\,\mathrm{Mpc}$-thick slice for two cosmologies, with marker size indicating halo mass; emulator haloes (orange crosses) follow the Quijote haloes (blue circles), with particularly good agreement for massive haloes. Panel (c) shows a $250\,h^{-1}\,\mathrm{Mpc}$ sub-region of a $16\,h^{-1}\,\mathrm{Mpc}$-thick slice, comparing haloes generated from the original dark matter fields (blue circles) with those generated after a $90^\circ$ rotation in the $X$--$Y$ plane (orange crosses) and after a reflection about the $X$ axis (green crosses), with the resulting positions transformed back to the original frame.}
    \label{fig:halo_cats}
\end{figure*}

We begin with a visual comparison between the emulator and Quijote halo catalogues. Panels (a) and (b) in Fig.~\ref{fig:halo_cats} show the halo distributions in a $10\,h^{-1}\,\mathrm{Mpc}$-thick slice, with marker size encoding halo mass. Overall, the spatial clustering pattern of the emulator haloes closely follows that of the Quijote haloes for both cosmologies, despite their halo abundances differing by approximately a factor of two. The emulator has therefore learned the dependence of halo abundance and clustering on cosmology. The agreement is particularly good for massive haloes. Nevertheless, some discrepancies are visible for low-mass haloes for two likely reasons. First, the halo sentence is ordered by decreasing mass. The prediction of low-mass haloes is conditioned on the previously predicted massive haloes. During training, this conditioning is performed using the ground-truth preceding haloes, whereas during generation it relies on previously generated haloes, which inevitably contain prediction errors. These errors can propagate along the sequence and degrade the accuracy of later, lower-mass halo predictions. Secondly, the input dark matter fields have a spatial resolution of $2\,h^{-1}\,\mathrm{Mpc}$, which may not contain sufficient small-scale information to accurately determine the positions of low-mass haloes. Consistently, the training loss is higher for later tokens than for earlier ones.

\subsection{Rotational and reflection symmetries}
We next test whether the emulator has learned the rotational and reflection symmetries of the underlying halo distribution, neither of which is explicitly enforced by the model architecture or introduced through data augmentation during training. Panel (c) in Fig.~\ref{fig:halo_cats} shows a $250\,h^{-1}\,\mathrm{Mpc}$ sub-region in a $16\,h^{-1}\,\mathrm{Mpc}$-thick slice. Blue circles denote the haloes generated from the original dark matter fields. Orange crosses denote the catalogue obtained by rotating the input fields by $90^\circ$ in the $X$--$Y$ plane, generating haloes from the rotated fields, and rotating the resulting positions back into the original frame; green crosses denote the analogous catalogue obtained under a reflection about the $X$ axis. In both cases the velocity components of the input fields are transformed consistently with the density. The three catalogues trace the same
structures, with clusters, filaments and voids recovered at the same locations, and the inset shows that individual massive haloes are reproduced at consistent positions and masses under both transformations. The overlap is nevertheless not exact, for two reasons. First, the three catalogues are independent stochastic realizations drawn from the model rather than deterministic predictions, so that even an exactly equivariant emulator would not reproduce individual haloes; the agreement is accordingly statistical rather than object-by-object. Secondly, the residual differences are concentrated among the low-mass haloes, for the reasons discussed above: their prediction is conditioned on previously generated massive haloes and is therefore sensitive to errors propagated along the sequence, and the $2\,h^{-1}\,\mathrm{Mpc}$ resolution of the input fields does not resolve the small-scale structure that determines their positions. Massive haloes, for which both effects are weakest, are recovered consistently under both transformations.

\begin{figure}
    \centering
    \capstart
    \webfigure{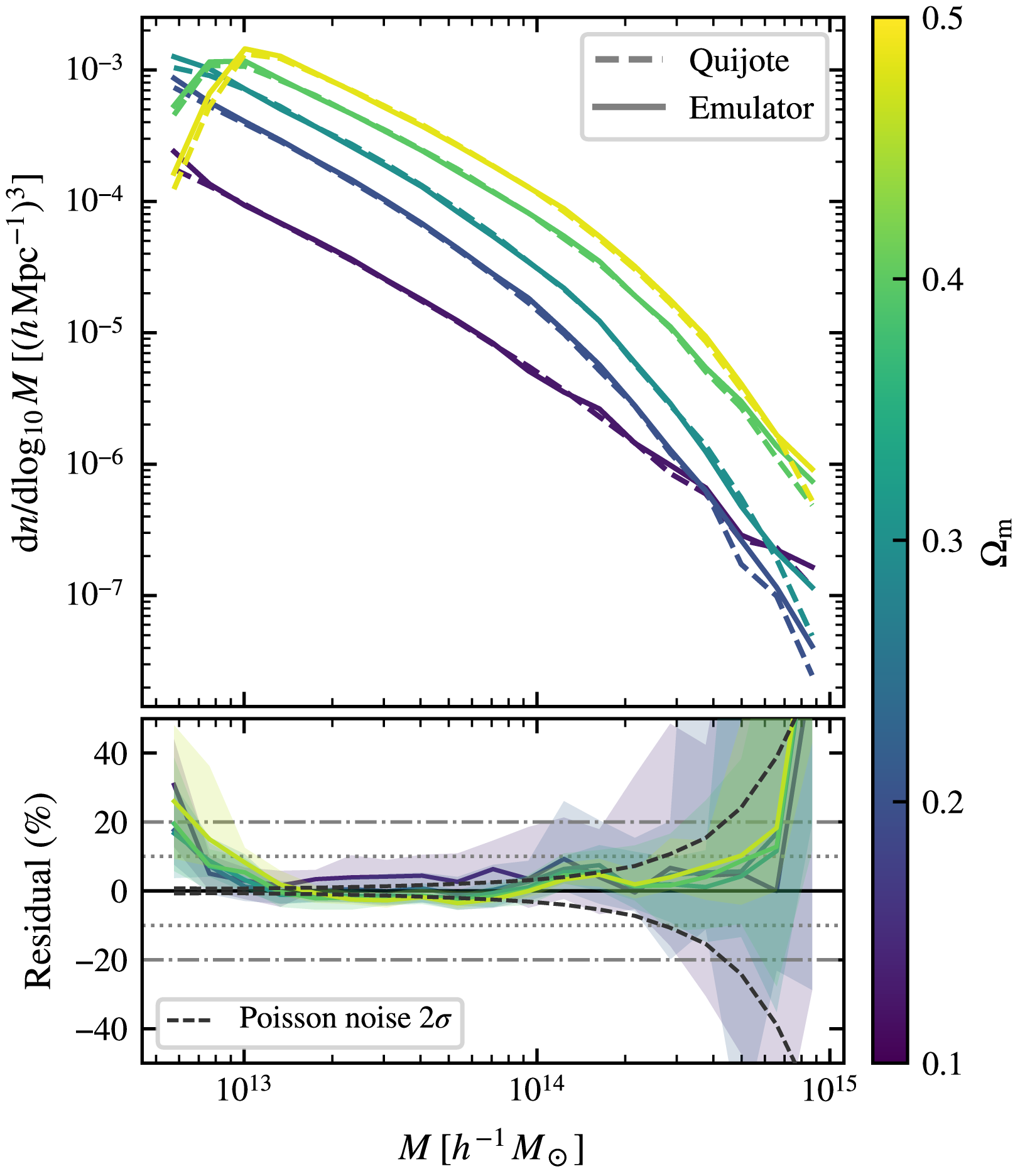}
        {\includegraphics[width=\linewidth]{WebFigures/fig03.png}}
        {\includegraphics[width=1.0\columnwidth]{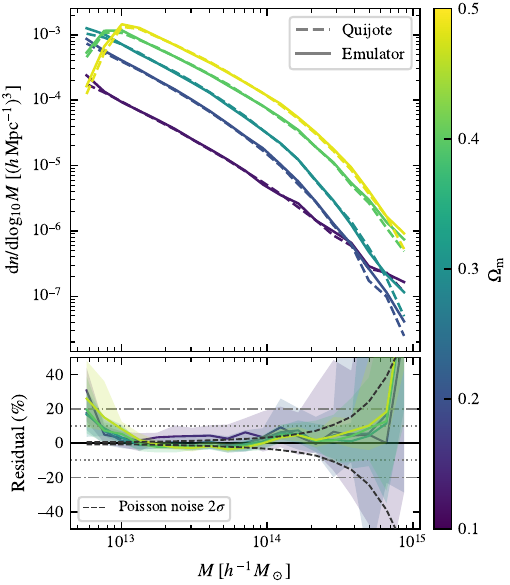}}
    \caption{The emulator captures the strong cosmology dependence of the halo mass function (HMF): residuals with respect to Quijote stay within 20~per cent over $10^{13}$--$10^{14}\,h^{-1}\,\mathrm{M}_{\odot}$, and within 10~per cent over that range for $\Omega_{\rm m}\gtrsim0.2$. Upper panel: HMFs for five representative cosmologies. Lower panel: residuals, defined as $(\mathrm{HMF}_{\mathrm{emulator}}/\mathrm{HMF}_{\mathrm{Quijote}}-1)\times100\,\text{per cent}$, for the 100 test cosmologies divided into five $\Omega_{\rm m}$ bins; solid lines show the median residuals, and shaded regions indicate the 2.5th--97.5th percentile ranges. The grey dot-dashed and dotted lines mark the $\pm20\,\text{per cent}$ and $\pm10\,\text{per cent}$ residual levels, respectively. The dark dashed lines show the expected $\pm2\sigma$ Poisson noise, $\pm2\sqrt{N}/N$, where $N$ is the median number of Quijote haloes per mass bin across the 100 test cosmologies. The low-mass cut-off at high $\Omega_{\rm m}$ reflects the finite mass resolution of the $N$-body simulations.}
    \label{fig:hmf}
\end{figure}

\subsection{Halo mass function}
\begin{figure*}
    \centering
    \capstart
    \webfigure{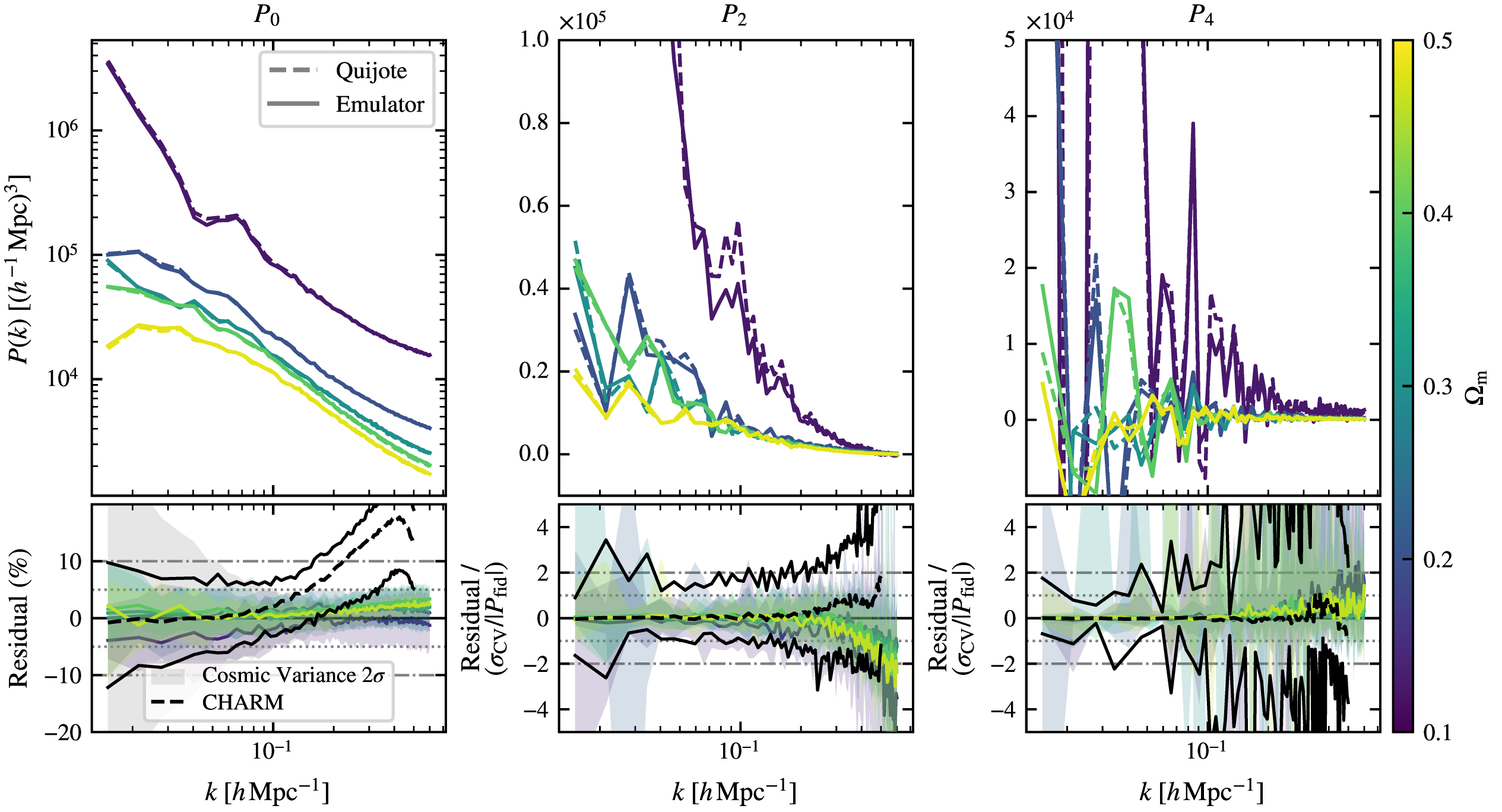}
        {\includegraphics[width=1.45\linewidth]{WebFigures/fig04.png}}
        {\includegraphics[width=0.95\textwidth]{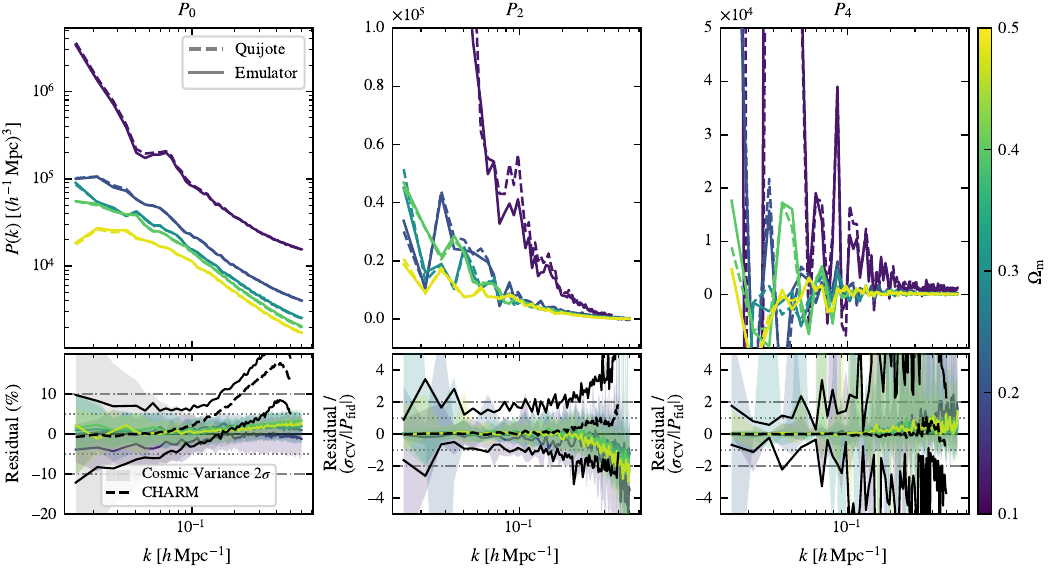}}
    \caption{The emulator reproduces the redshift-space halo power spectrum multipoles of Quijote, with monopole residuals within 10~per cent up to $k=0.6\,h\,\mathrm{Mpc}^{-1}$ for all test cosmologies, and outperforms CHARM at $k>0.2\,h\,\mathrm{Mpc}^{-1}$. Coloured lines and shaded regions follow the conventions of Fig.~\ref{fig:hmf}. In the first lower panel, the grey shaded region shows the $2\sigma$ cosmic variance, and the grey dot-dashed and dotted lines mark the $\pm10\,\text{per cent}$ and $\pm5\,\text{per cent}$ residual levels, respectively. The second and third lower panels show $(P_{\rm emulator}-P_{\rm Quijote})/|P_{\rm Quijote}|/(\sigma_{\rm CV}/|P_{\rm fid}|)$ for $P_2$ and $P_4$, respectively, where $\sigma_{\rm CV}$ is the cosmic-variance standard deviation and $P_{\rm fid}$ the mean multipole of the 100 fiducial Quijote simulations. Black dashed lines show the median CHARM residual across the 100 test cosmologies, and black solid lines enclose its 2.5th--97.5th percentile range.}
    \label{fig:halo_pk}
\end{figure*}

\begin{figure}
    \centering
    \capstart
    \includegraphics[width=0.96\linewidth]{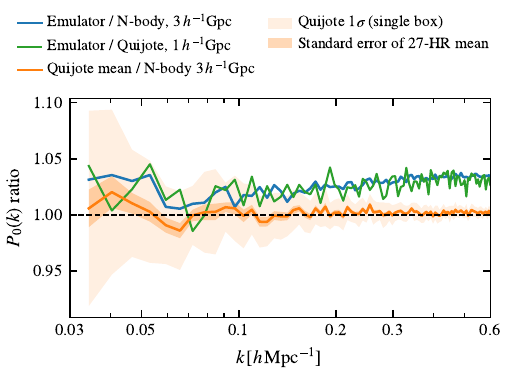}
  \caption{The emulator scales to larger volumes. Blue: emulator-generated
catalogue in a $3\,h^{-1}\,\mathrm{Gpc}$ box relative to a new $N$-body simulation
of the same box size. Orange: mean of 27 Quijote high-resolution
$1\,h^{-1}\,\mathrm{Gpc}$ realizations relative to the $3\,h^{-1}\,\mathrm{Gpc}$
$N$-body simulation. Green: emulator-generated $1\,h^{-1}\,\mathrm{Gpc}$ catalogue
relative to the Quijote realization with the same initial conditions.
The light and dark orange bands show the single-realization $1\sigma$ scatter
and the standard error of the mean of the 27 Quijote realizations.}
    \label{fig:pk_3Gpc}
\end{figure}

To quantify the accuracy of the emulator in predicting halo abundances, we compute the halo mass function (HMF), as shown in Fig.~\ref{fig:hmf}. The upper panel shows the HMFs for five representative cosmologies. The agreement between the emulator and Quijote demonstrates that the emulator captures the strong cosmology dependence of halo abundance over a nearly order-of-magnitude variation. The lower panel presents the residuals, defined as $(\mathrm{HMF}_{\mathrm{emulator}}/\mathrm{HMF}_{\mathrm{Quijote}}-1)\times100\,\text{per cent}$. We divide the 100 test cosmologies into five $\Omega_{\rm m}$ bins; the solid lines show the median residuals, and the shaded regions indicate the 2.5th--97.5th percentile ranges.
For high-$\Omega_{\rm m}$ cosmologies, the HMF shows a low-mass cut-off due to the finite mass resolution of the $N$-body simulations. The red curves in the upper panel correspond to $\Omega_{\rm m}=0.4841$, with a particle mass of $1.25\times10^{11}\,h^{-1}\,\mathrm{M}_{\odot}$. Since the ROCKSTAR halo catalogues in the Quijote high-resolution LH suite require at least 100 particles per halo, the corresponding minimum halo mass is $1.25\times10^{13}\,h^{-1}\,\mathrm{M}_{\odot}$, consistent with the cut-off scale seen in the upper panel.

\raggedbottom
Over the mass range $10^{13}$--$10^{14}\,h^{-1}\,\mathrm{M}_{\odot}$, the residuals are within 20 per cent, and within 10 per cent for cosmologies with $\Omega_{\rm m}\gtrsim0.2$. At higher masses, the residuals increase because massive haloes are rare and subject to stronger statistical fluctuations. Below $10^{13}\,h^{-1}\,\mathrm{M}_{\odot}$, the emulator tends to overpredict the halo abundance, especially for high-$\Omega_{\rm m}$ cosmologies.
During training, we found a trade-off between the accuracy of the low-mass HMF and that of the small-scale power spectrum. Since our main observables are galaxies, which preferentially occupy more massive haloes, and given the limited reliability of the low-mass HMF due to finite mass resolution, we select the checkpoint that better reproduces the small-scale power spectrum, at the expense of the low-mass HMF accuracy.

\subsection{Halo clustering summary statistics}

\begin{figure*}
    \centering
    \capstart
    \webfigure{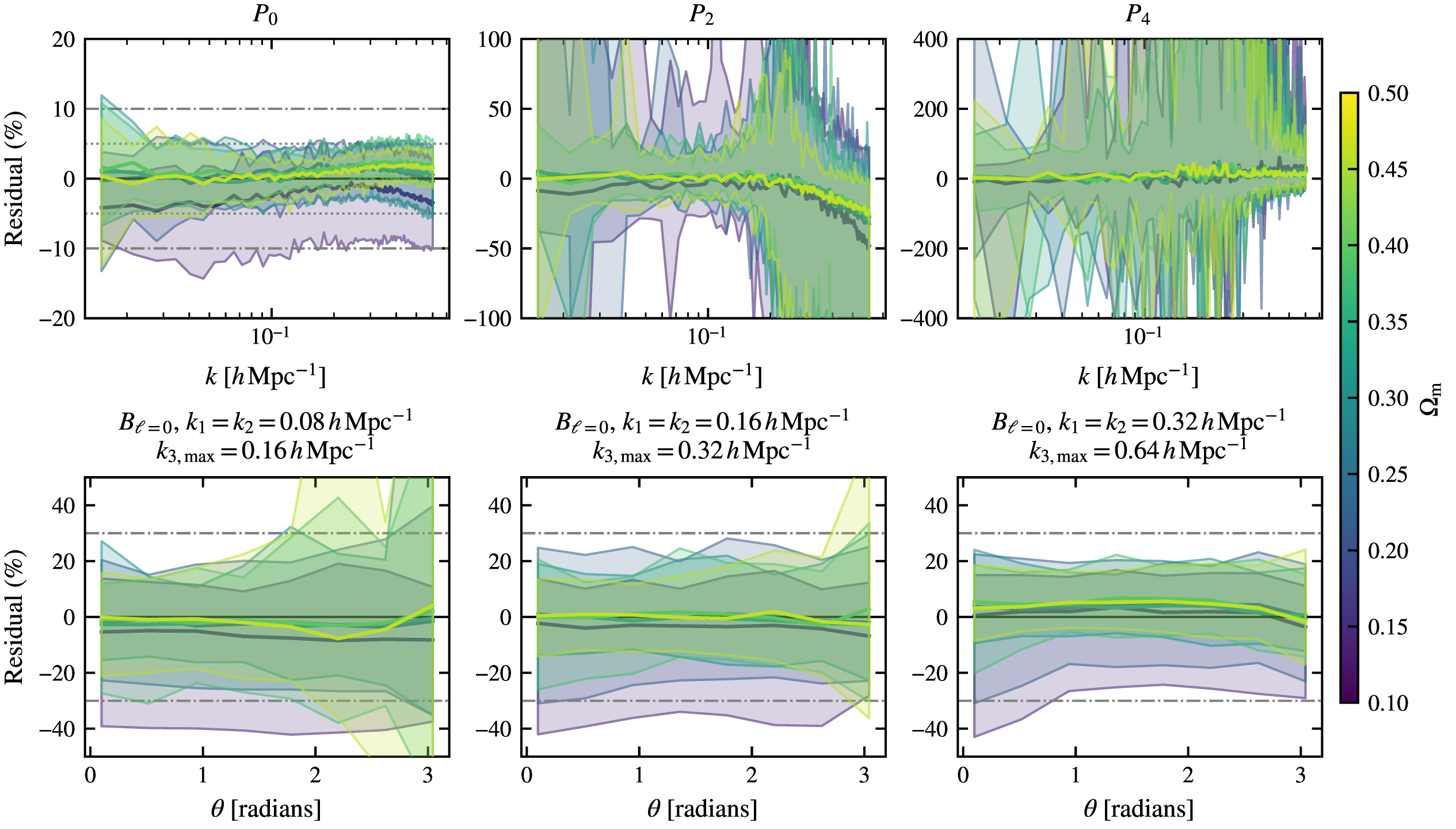}
        {\includegraphics[width=1.45\linewidth]{WebFigures/fig06.png}}
        {\includegraphics[width=0.95\textwidth]{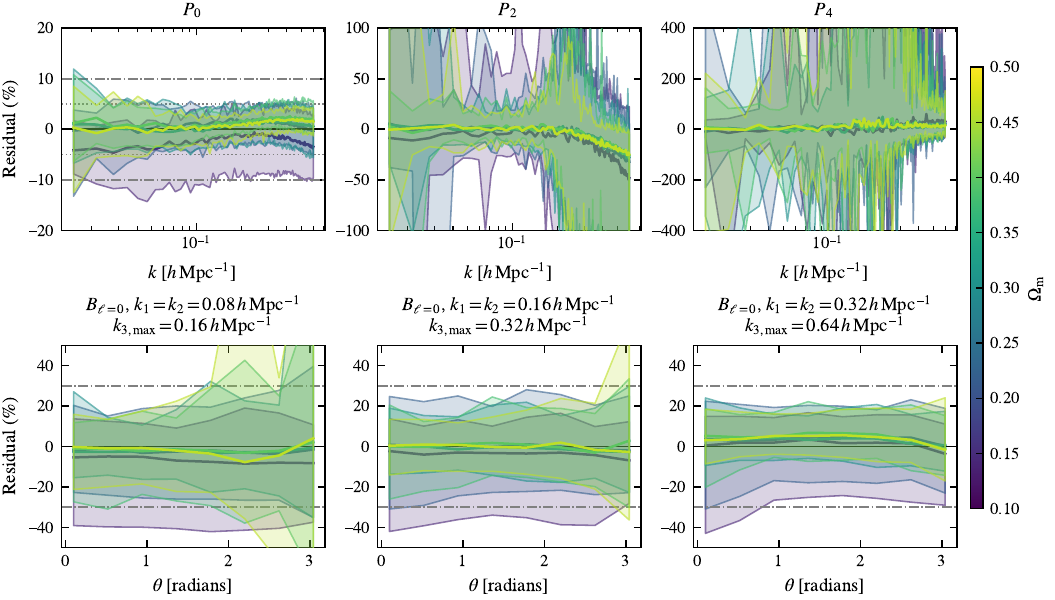}}
    \caption{Galaxy catalogues built from emulator haloes reproduce the Quijote redshift-space galaxy power spectrum and bispectrum across a broad range of HOD parameters, a test of the joint distribution of halo masses, concentrations, positions, and velocities. The conventions are the same as those in the first lower panel of Fig.~\ref{fig:halo_pk}. For $P_\ell$, we plot ${\rm residual}=(P_{\ell,{\rm emulator}}-P_{\ell,{\rm Quijote}})/|P_{\ell,{\rm Quijote}}|\times100\,\text{per cent}$ for $\ell=0,2,4$.}
    \label{fig:galaxy_pk_bk}
\end{figure*}

\begin{figure}
    \centering
    \capstart
    \webfigure{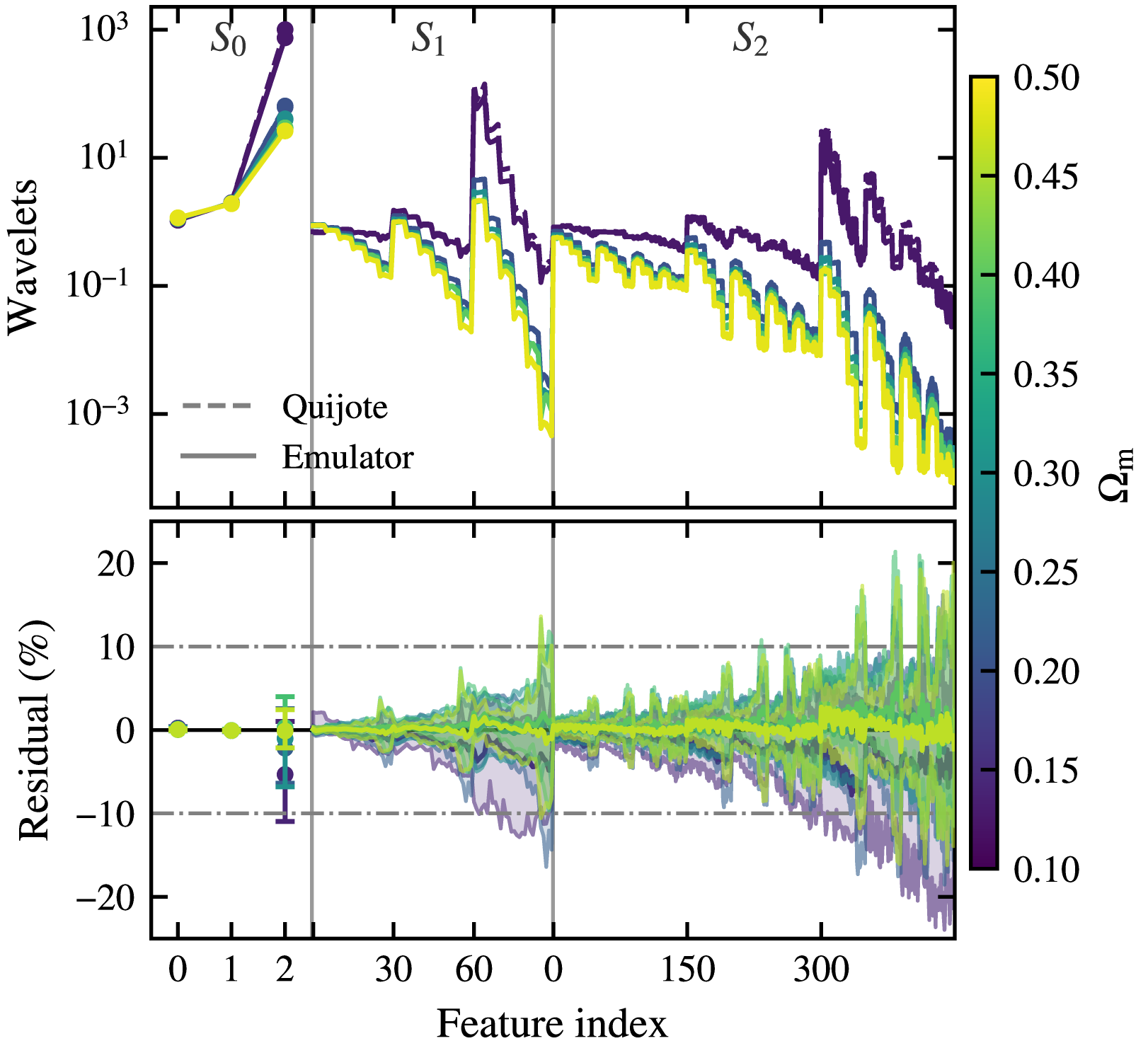}
        {\includegraphics[width=\linewidth]{WebFigures/fig07.png}}
        {\includegraphics[width=0.96\linewidth]{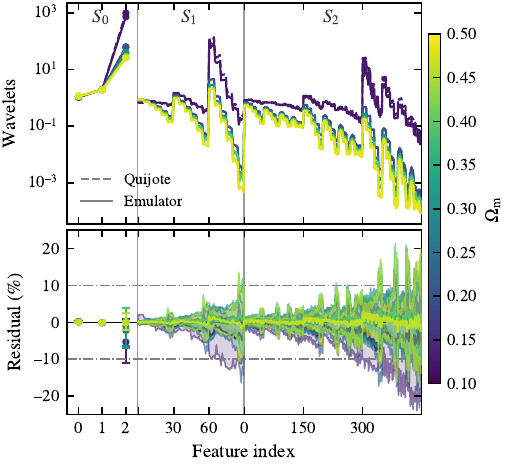}}
  \caption{The emulator reproduces the 543 redshift-space WST coefficients of the Quijote galaxy catalogues to within a few per cent for most features; the residual spikes fall at block boundaries, where the coefficients approach zero. The conventions are the same as in Fig.~\ref{fig:hmf}. In the lower panel, the grey dot-dashed lines mark the $\pm10\,\text{per cent}$ residual levels.}
    \label{fig:galaxy_wst}
\end{figure}

To assess the emulator's ability to reproduce halo clustering in redshift space, including halo positions and velocities, we measure the redshift-space power spectrum and bispectrum as described in Section~\ref{sec:summary_statistics}, as shown in Fig.~\ref{fig:halo_pk} and Fig.~\ref{fig:halo_bk}, respectively. We use 100 high-resolution Quijote simulations at the fiducial cosmology to estimate the cosmic variance, with the corresponding $2\sigma$ range shown by the grey bands. We also compare our power spectrum predictions with a new version of CHARM \citep{2025PhRvD.112j3503P}, shown by the black curves in the lower panels of Fig.~\ref{fig:halo_pk}. The black dashed lines indicate the median residual across 100 test cosmologies, while the solid lines enclose the 2.5th--97.5th percentile range. For the power-spectrum monopole $P_0$, the emulator achieves good agreement with Quijote: the fractional residual [$(P_{0,{\rm emulator}}/P_{0,{\rm Quijote}}-1)\times100\,\text{per cent}$] remains within 10~per cent over $0.01\leq k\leq0.6\,h\,\mathrm{Mpc}^{-1}$ across all test cosmologies, and within 5~per cent over $0.03\leq k\leq0.6\,h\,\mathrm{Mpc}^{-1}$ for cosmologies with $\Omega_{\rm m}\gtrsim0.2$. On large scales, the residuals are smaller than the cosmic variance because the emulator and Quijote simulations are evaluated using matched initial phases. The residuals are comparable to those of CHARM on large scales; however, at $k>0.2\,h\,\mathrm{Mpc}^{-1}$, CHARM increasingly overpredicts the clustering amplitude, whereas our emulator maintains better agreement with Quijote.

\flushbottom
Because the quadrupole $P_2$ and hexadecapole $P_4$ approach zero on large scales, their fractional residuals become noisy. We therefore normalize the residuals by the cosmic variance uncertainty. Specifically, we consider $(P_{\rm emulator}-P_{\rm Quijote})/|P_{\rm Quijote}|/(\sigma_{\rm CV}/|P_{\rm fid}|)$ for $P_2$ and $P_4$. The shaded regions indicate the 2.5th--97.5th percentile ranges, which show that the residuals are generally at the level of the cosmic variance. The bispectrum residuals remain within $30\,\text{per cent}$ and are likewise comparable to the cosmic variance.

To assess the scalability of our model, we apply it to a $(3\,h^{-1}\,\mathrm{Gpc})^3$ volume at the Quijote fiducial cosmology, $\Omega_{\mathrm{m}}=0.3175$, $\Omega_{\mathrm{b}}=0.049$, $h=0.6711$, $n_{\mathrm{s}}=0.9624$, and $\sigma_8=0.834$. Generating the full halo catalogue, containing approximately 17 million haloes, takes 12~min on 8 NVIDIA GH200 GPUs (96~GB each), while preparing the input dark matter fields takes 6~min on the same hardware. Due to the memory requirements of the simulation, we used the multi-GPU version of DISCO-DJ\footnote{
\url{https://github.com/yaozhang1206/DISCO-DJ/tree/multigpu-kit}} to generate these fields. See Appendix~\ref{app:multigpu} for implementation details.

For comparison, we run a full $(3\,h^{-1}\,\mathrm{Gpc})^3$ $N$-body simulation with $3072^3$ dark matter particles using GADGET-III~\citep{Springel2005}, requiring approximately 150,000 CPU core-hours. As shown in Fig.~\ref{fig:pk_3Gpc}, the emulator reproduces the $N$-body halo power spectrum monopole with similar errors in the $(1\,h^{-1}\,\mathrm{Gpc})^3$ and $(3\,h^{-1}\,\mathrm{Gpc})^3$ volumes, demonstrating that its clustering accuracy is maintained as the simulation volume increases.

\begin{figure*}
    \centering
    \capstart
    \webfigure{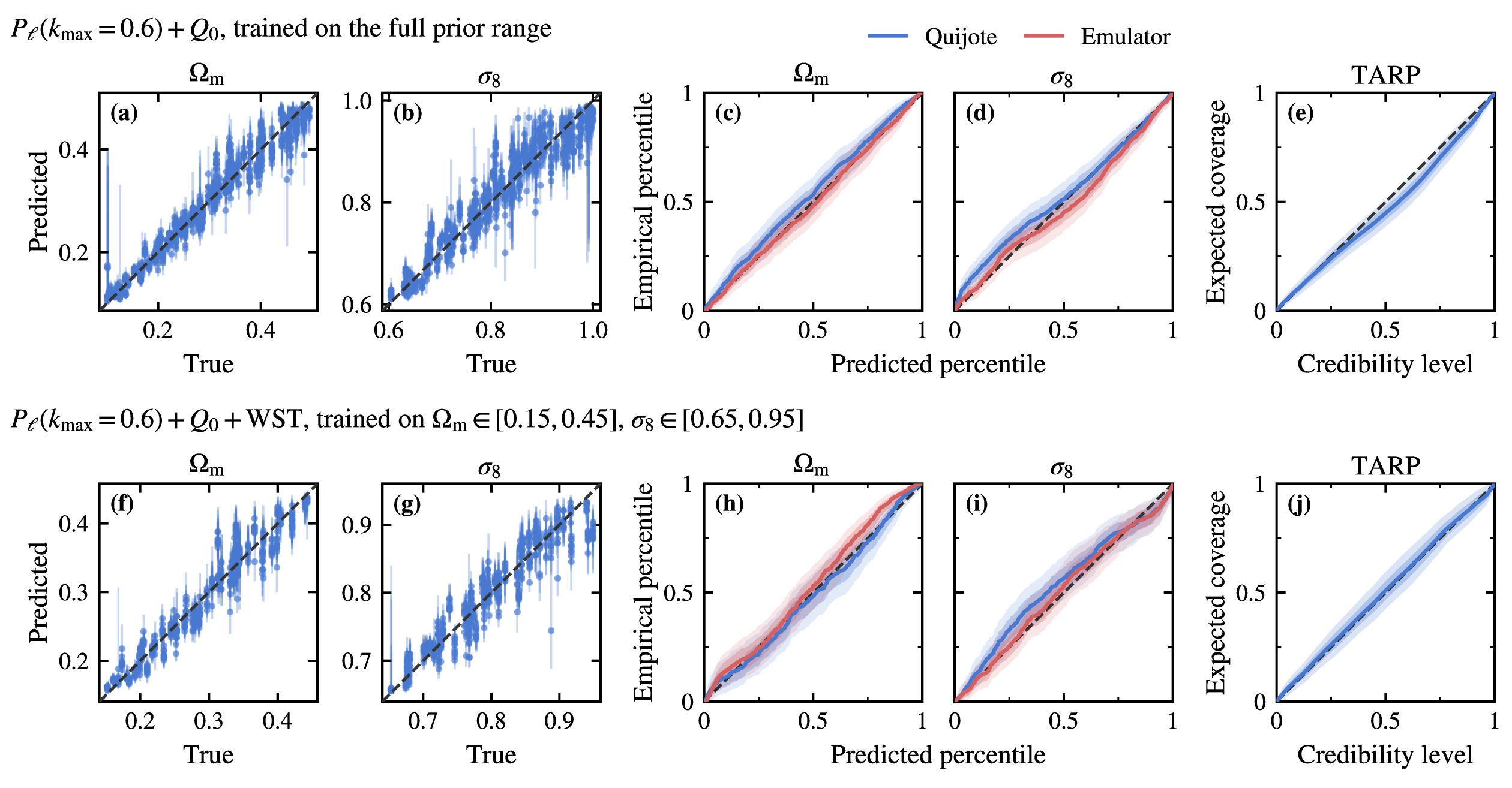}
        {\includegraphics[width=1.45\linewidth]{WebFigures/fig08.png}}
        {\includegraphics[width=1.0\textwidth]{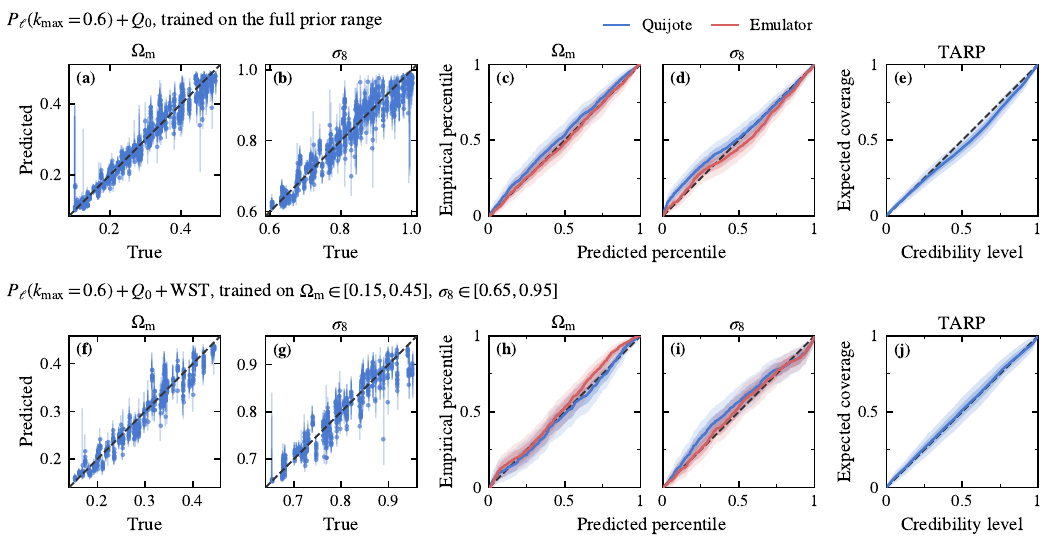}}
    \caption{NPE trained on emulator galaxy catalogues recovers $\Omega_{\rm m}$ and $\sigma_8$ from held-out Quijote galaxy catalogues without visible bias and with posterior coverage close to calibrated. Top row: $P_0+P_2+P_4$ ($k_{\rm max}=0.6\,h\,\mathrm{Mpc}^{-1}$) plus $Q_0(k_1=k_2=k)$ at $k\in\{0.08,0.16,0.32\}\,h\,\mathrm{Mpc}^{-1}$, trained and tested over the full LH parameter range. Bottom row: $P_0+P_2+P_4+Q_0+\mathrm{WST}$, with $\Omega_{\rm m}\in[0.15,0.45]$ and $\sigma_8\in[0.65,0.95]$. Panels (a,b,f,g): predicted versus true $\Omega_{\rm m}$ and $\sigma_8$, with posterior medians, 16th--84th percentile intervals, and the one-to-one line. Panels (c,d,h,i): marginal coverage tests; blue shows held-out Quijote catalogues and red shows self-consistency tests on emulator catalogues, with shaded bands indicating $1\sigma$ and $2\sigma$ uncertainties from 1000 bootstrap resamples. Since the ten catalogues of a simulation share its cosmology and halo field, each resample draws simulations with replacement and keeps all of their catalogues together. Panels (e,j): tests of accuracy with random points (TARP)~\citep{Lemos2023TARP} of joint-posterior calibration; the blue curve shows the mean coverage over 100 bootstrap resamples, with dark and light bands denoting the $1\sigma$ and $2\sigma$ scatter.}
    \label{fig:validation}
\end{figure*}

\subsection{Galaxy clustering summary statistics}

Fig.~\ref{fig:galaxy_pk_bk} shows the residuals of the redshift-space power spectrum and bispectrum measured from galaxy catalogues constructed by applying the HOD model to the emulator and Quijote halo catalogues, as described in Section~\ref{sec:galaxies}. Overall, the residuals exhibit similar behaviour to those of the underlying halo catalogues, although somewhat larger deviations are observed for cosmologies with $\Omega_{\rm m}\lesssim0.2$. Importantly, the agreement between the emulator and Quijote galaxy catalogues persists across a broad range of HOD parameters, a stringent test of the emulator's ability to jointly reproduce the halo mass, position, and velocity distributions. Matching the halo mass function and clustering statistics alone would not guarantee accurate galaxy statistics if the joint distribution of halo properties were not correctly reproduced.

Fig.~\ref{fig:galaxy_wst} shows the 543 WST coefficients of the galaxy catalogues in redshift space, as described in Section~\ref{sec:summary_statistics}. The emulator reproduces the Quijote coefficients to within a few per cent for the vast majority of features, with the residuals of $S_0$ consistent with zero across all cosmologies. For $S_1$, the residuals are generally small ($\lesssim5\,\text{per cent}$), but exhibit spikes near feature indices $\sim30$, $\sim60$, and $\sim90$, corresponding to the boundaries between the three moment blocks ($p=1/2$, $1$, and $2$) in the flattened array. At these boundaries, the trailing large-scale coefficients approach zero, causing the fractional residual to become large even when the absolute emulator error remains small. The $S_2$ coefficients exhibit a similar pattern, with residuals peaking near the boundaries between different $(j_1,j_2)$ scale pairs. For the majority of coefficients with substantial statistical weight, the emulator achieves accuracy at the level of a few per cent across the full cosmological parameter space explored. This agreement indicates that the emulator reproduces not only the overall clustering amplitude, but also the non-Gaussian morphology and cross-scale couplings captured by the WST coefficients.

\section{Cosmological inference}
\label{sec:inference_results}

We now test whether the NPE ensemble trained on emulator-generated catalogues recovers unbiased cosmological parameters when applied to the Quijote simulation catalogues. Fig.~\ref{fig:validation} summarizes the results. Blue points and curves show tests on summary statistics measured from the Quijote galaxy catalogues, while red curves in panels (c), (d), (h) and (i) show a self-consistency test on held-out emulator galaxy catalogues. The upper row uses the redshift-space power spectrum multipoles ($P_0+P_2+P_4$, $k_{\rm max}=0.6\,h\,\mathrm{Mpc}^{-1}$) combined with the reduced bispectrum $Q_0(k_1=k_2=k)$ from equation~\eqref{eq:reduced-bispectrum} at $k\in\{0.08,0.16,0.32\}\,h\,\mathrm{Mpc}^{-1}$; the lower row additionally includes the WST coefficients ($P_0+P_2+P_4+Q_0+{\rm WST}$), as described in Sections~\ref{sec:summary_statistics} and \ref{sec:inference}. For $P_0+P_2+P_4+Q_0$ the NPE is trained and tested over the full parameter range of the LH suite (3900 cosmologies, 39000 galaxy catalogues). For $P_0+P_2+P_4+Q_0+{\rm WST}$ we instead restrict training and testing to $\Omega_{\rm m}\in[0.15,0.45]$ and $\sigma_8\in[0.65,0.95]$ (2190 cosmologies, 21900 galaxy catalogues), because training on the full range yields systematically over-predicted $\sigma_8$. Thus, the applicable cosmological parameter range depends on the summary-statistic combination, and the results below should be interpreted accordingly.

Panels (a), (b), (f) and (g) compare the posterior medians (points) and 16th--84th percentile ranges (error bars) inferred from the Quijote statistics with the true values. Both parameters are recovered without visible bias and scatter tightly about the one-to-one relation.

Panels (c), (d), (h) and (i) show the corresponding marginal coverage (rank-statistic) tests. For each test pair $(\boldsymbol{x},\boldsymbol{\theta})$ we compute the rank of the true parameter among posterior samples drawn from the NPE conditioned on $\boldsymbol{x}$, and plot the empirical CDF of these ranks against the nominal credible level; a perfectly calibrated posterior lies on the diagonal. Shaded bands are $1\sigma$ and $2\sigma$ uncertainties from 1000 bootstrap resamplings of the ranks. For both statistic combinations the coverage curves deviate mildly from the diagonal. We attribute this to the finite capacity of the density estimator and the limited number of training cosmologies. The Quijote and emulator curves agree within their $2\sigma$ uncertainties, and we therefore conclude that training on emulator-predicted summary statistics introduces no measurable bias relative to the Quijote statistics themselves, consistent with panels (a), (b), (f) and (g). Panels (e) and (j) complement these marginal tests with tests of accuracy with random points (TARP)~\citep{Lemos2023TARP}, which assess joint-posterior calibration, with agreement along the diagonal indicating consistency between nominal and empirical coverage.

\begin{figure*}
    \centering
    \capstart
    \includegraphics[width=0.95\textwidth]{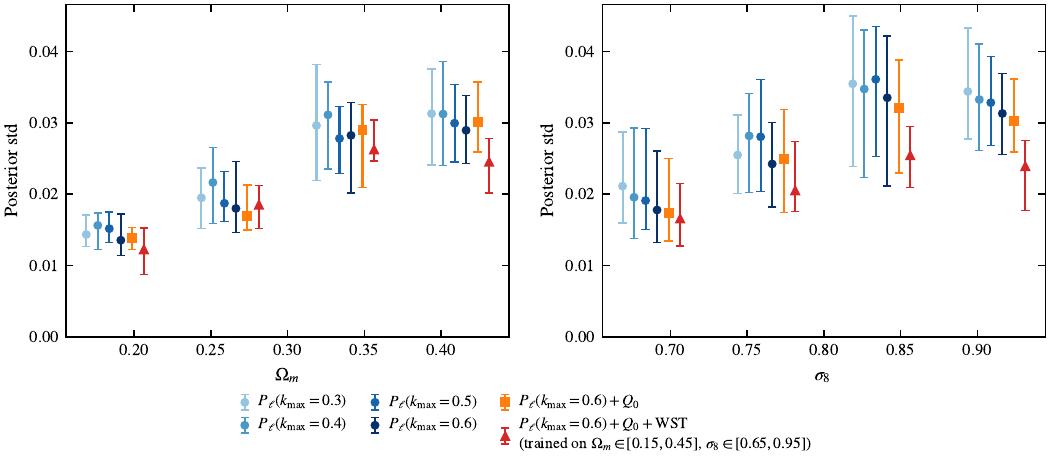}
    \caption{Posterior widths on $\sigma_8$, and on $\Omega_{\rm m}$ at high $\Omega_{\rm m}$, generally shrink as $k_{\rm max}$ increases from 0.3 to $0.6\,h\,\mathrm{Mpc}^{-1}$, while adding $Q_0$ gives little further improvement. The panels show the posterior standard deviation on $\Omega_{\rm m}$ (left) and $\sigma_8$ (right) as a function of the true parameter value, binned over the Quijote test set with $\Omega_{\rm m}\in[0.15,0.45]$ and $\sigma_8\in[0.65,0.95]$. Markers show the median and error bars the 16th--84th percentile range. Circles (light to dark blue) show $P_\ell=P_0+P_2+P_4$ at $k_{\rm max}=0.3,0.4,0.5,0.6\,h\,\mathrm{Mpc}^{-1}$; the orange square shows $P_\ell(k_{\rm max}=0.6)+Q_0$; the red triangle shows $P_\ell(k_{\rm max}=0.6)+Q_0+\rm{WST}$. The $P_\ell$ and $P_\ell+Q_0$ combinations are trained over the full LH parameter range, while $P_\ell+Q_0+\mathrm{WST}$ is trained within $\Omega_{\rm m}\in[0.15,0.45]$ and $\sigma_8\in[0.65,0.95]$.}
    \label{fig:posterior_std}
\end{figure*}

Fig.~\ref{fig:posterior_std} shows the posterior standard deviations of $\Omega_{\rm m}$ (left) and $\sigma_8$ (right), evaluated at the Quijote test points and binned by the true value of the corresponding parameter. The test set includes 56 cosmologies and 560 galaxy catalogues within $\Omega_{\rm m}\in[0.15,0.45]$ and $\sigma_8\in[0.65,0.95]$. Markers denote the median posterior standard deviation, with error bars spanning the 16th--84th percentiles. We compare the power spectrum multipoles, $P_\ell=P_0+P_2+P_4$, at increasing $k_{\rm max}$ with two additional summary statistics combinations evaluated at $k_{\rm max}=0.6\,h\,\mathrm{Mpc}^{-1}$: $P_\ell+Q_0$ and $P_\ell+Q_0+\mathrm{WST}$. The posterior standard deviations of $\sigma_8$ and high $\Omega_{\rm m}$ generally decrease as $k_{\rm max}$ increases from $0.3$ to $0.6\,h\,\mathrm{Mpc}^{-1}$, indicating that smaller-scale clustering provides additional constraining power. The slight increase in the posterior standard deviation for the second $\sigma_8$ bin at $k_{\rm max}=0.4$ and $0.5\,h\,\mathrm{Mpc}^{-1}$ may result from the limited number of cosmologies in this bin (only 18) and imperfections in NPE training. Adding $Q_0$ provides little improvement over the $P_\ell$-only constraints, possibly because we use only isosceles triangle configurations and the bispectrum monopole. The comparison between $P_\ell+Q_0+\mathrm{WST}$ and other summary statistics should be made with caution: the latter are trained over the full cosmological parameter range, whereas $P_\ell+Q_0+\mathrm{WST}$ is trained only within $\Omega_{\rm m}\in[0.15,0.45]$ and $\sigma_8\in[0.65,0.95]$, and therefore adopts a different prior. Nevertheless, WST is expected to provide complementary information by probing localized non-linear structures and the modulation of small-scale fluctuations by large-scale environments.

\raggedbottom
\section{Interpretability}
\label{sec:interpret}

To better understand the emulator’s accuracy in reproducing clustering statistics and recovering cosmological parameters, we analyse how it uses the dark matter field and previously generated haloes. In this section, we examine how the decoder connects halo properties, previously generated haloes, and the surrounding dark matter field; Appendix~\ref{app:interpebility} extends this analysis to spatial and value embeddings and token-level predictive distributions. Together, these diagnostics provide a qualitative interpretation of the model’s predictive performance.

\begin{figure}
    \centering
    \capstart
    \webfigure{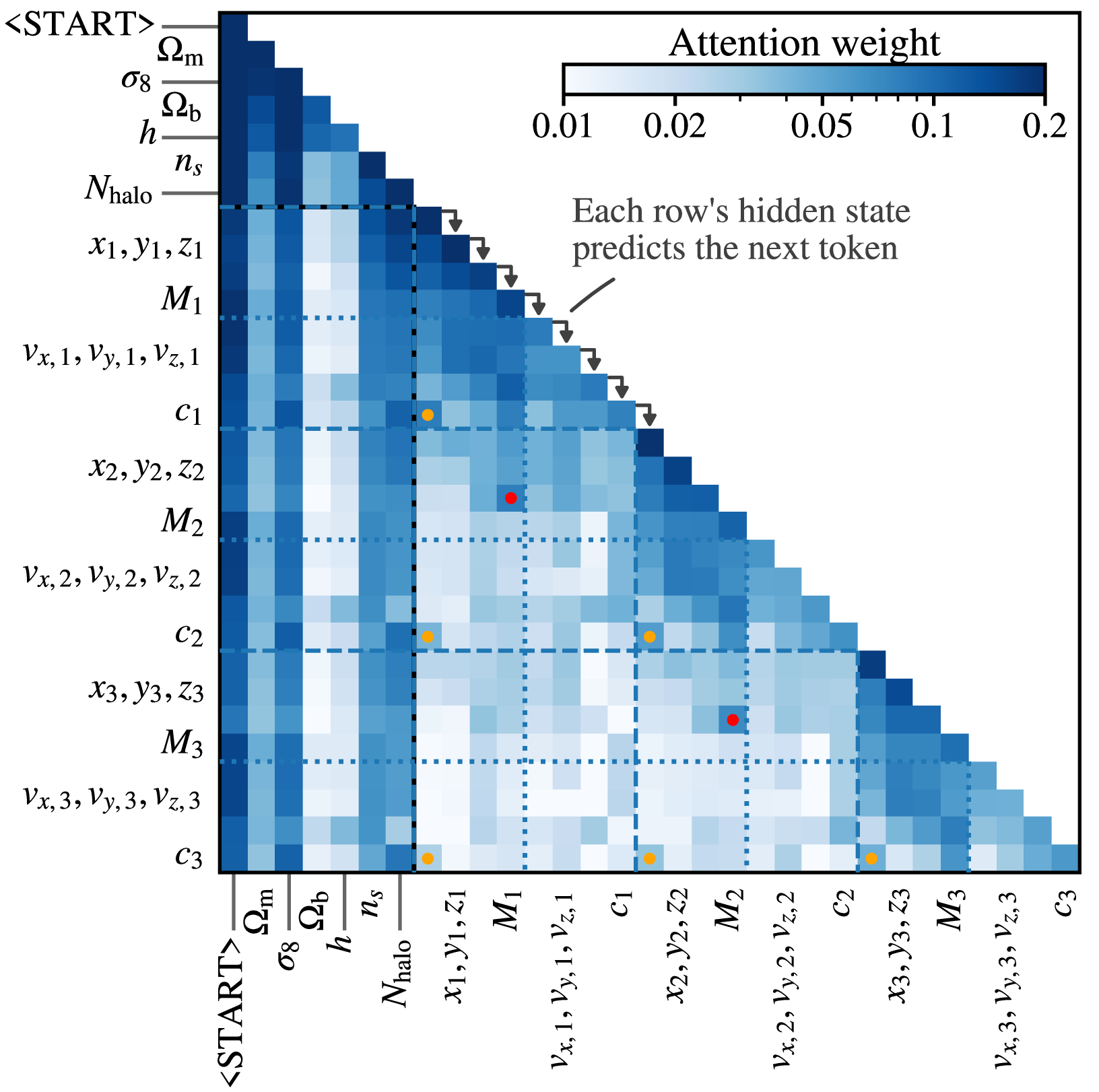}
        {\includegraphics[width=\linewidth]{WebFigures/fig10.png}}
        {\includegraphics[width=0.95\columnwidth]{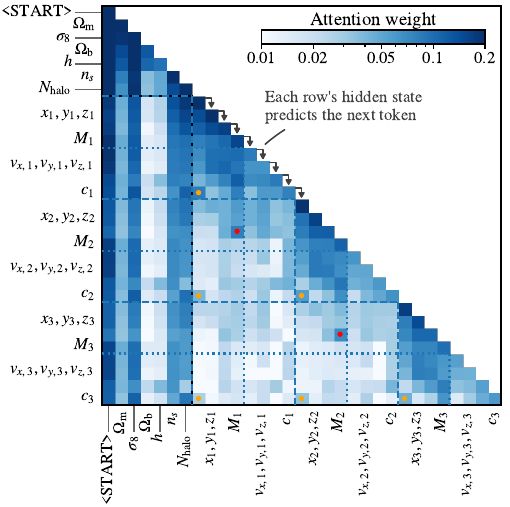}}
    \caption{Decoder self-attention treats each halo as a coherent unit and conditions each new halo position on all previously generated haloes. Weights are averaged over all 8 layers and 12 heads for a representative cosmology; for clarity we show only the first three haloes of the generated sequence. Rows and columns index the token sequence: \texttt{START}, the five cosmological parameters, $N_{\rm halo}$, and each halo's position, mass, velocity, and concentration. Dashed lines mark the start of each halo's block; dotted lines separate its mass and velocity tokens. Orange markers show attention from the $x$-position prediction to every previously generated halo's $x$-token; red markers show attention from the mass prediction to the immediately preceding halo's mass token.}

    \label{fig:self_attn}
\end{figure}

Fig.~\ref{fig:self_attn} shows the self-attention weights of the decoder, averaged over all 8 layers and 12 heads per layer, for a representative cosmology. Because the decoder is causal, each row can only attend to itself and preceding tokens, producing the lower-triangular structure. Dashed lines mark the start of each new halo's block, and dotted lines separate the mass token from the velocity tokens within each block. The dark blue triangular blocks along the diagonal show that each halo's properties attend most strongly to other properties of the same halo, indicating the model learns to treat each halo as a coherent unit before conditioning on previously generated haloes. Beyond this local structure, we highlight two inter-halo, property-specific patterns: the orange markers trace the attention paid to the $x$-token of every previously generated halo when the model forms the hidden state that will predict the next halo's $x$ position, i.e. each new position is generated conditioned on the full set of previously placed halo coordinates, not merely the most recent one, consistent with the model learning the spatial clustering of haloes. The red markers show a more local dependency: the hidden state used to predict a halo's mass attends most strongly to the mass of the immediately preceding halo, reflecting the fact that haloes are ordered by descending mass, making the immediately preceding halo's mass the most predictive local reference for the current one. Among the five cosmological parameters, $\Omega_{\rm m}$, $\sigma_8$, and $n_{\rm s}$ receive noticeably more attention than $\Omega_{\rm b}$ and $h$, indicating that the model relies more heavily on these three parameters to generate the halo catalogue.

\floatplacement{figure}{!b}
\floatplacement{figure}{htbp}

\begin{figure}
    \centering
    \capstart
    \webfigure{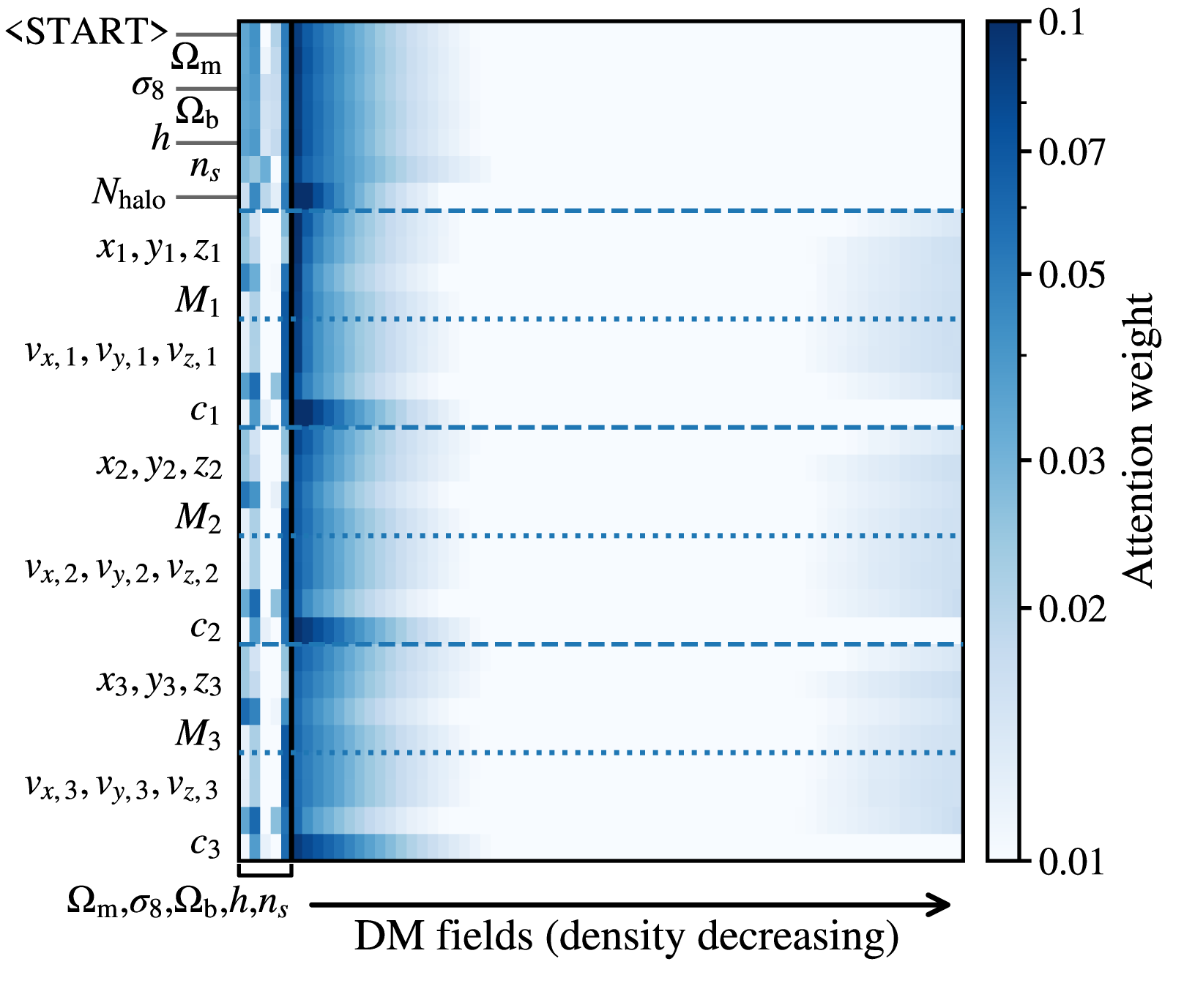}
        {\includegraphics[width=\linewidth]{WebFigures/fig11.png}}
        {\includegraphics[width=0.95\columnwidth]{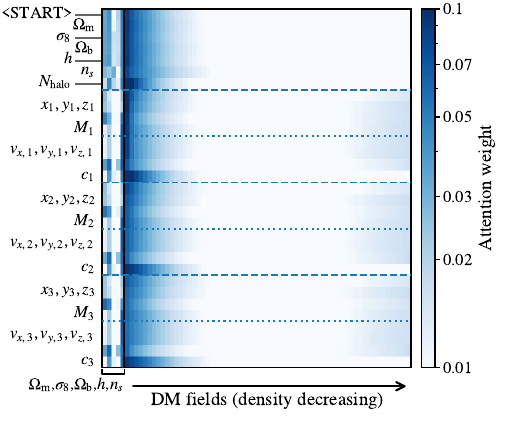}}
    \caption{Decoder cross-attention to the encoded dark-matter field concentrates on the highest-density regions, most strongly for the first (most massive) halo. Weights are averaged over all 8 layers and 12 heads. Columns index the encoder tokens: the five cosmological parameters, followed by the 64 dark-matter field features ordered by decreasing local density (left to right). Rows index the decoder token sequence as in Fig.~\ref{fig:self_attn}. Dashed lines mark the start of each halo's block; dotted lines separate its mass and velocity tokens.}
    \label{fig:cross_attn}
\end{figure}

Fig.~\ref{fig:cross_attn} shows the cross-attention weights from the decoder to the encoded dark-matter field, again averaged over all 8 layers and 12 heads. The encoder-side columns are ordered as the five cosmological parameters followed by the 64 dark-matter field features, sorted by decreasing local density from left to right. Attention is strongest on the highest-density regions, then drops and remains low across the intermediate-density range, before rising slightly again towards the lowest-density regions, indicating that the model relies primarily on the highest-density peaks, but also retains some sensitivity to the emptiest regions of the field, with the intermediate-density range contributing comparatively little. This density dependence is sharpest for the first halo: the $N_{\rm halo}$ row, whose output seeds the prediction of the first halo's position $x_1$, attends almost exclusively to the highest-density pixels, consistent with the first (most massive) halo forming at the most prominent peak. For later haloes, however, the relevant query row ($c_{i-1}$, whose output predicts $x_i$) shows a broader attention band that extends into lower-density regions, indicating that locating subsequent, generally less massive haloes requires the model to consider a wider portion of the density field rather than a single peak. Moreover, the attention for all properties of the first halo remains strongly concentrated on the highest-density field features, whereas the attention for subsequent haloes is comparatively more diffuse.

\floatplacement{figure}{!t}
\floatplacement{figure}{htbp}

\begin{figure}
    \centering
    \capstart
    \includegraphics[width=0.95\linewidth]{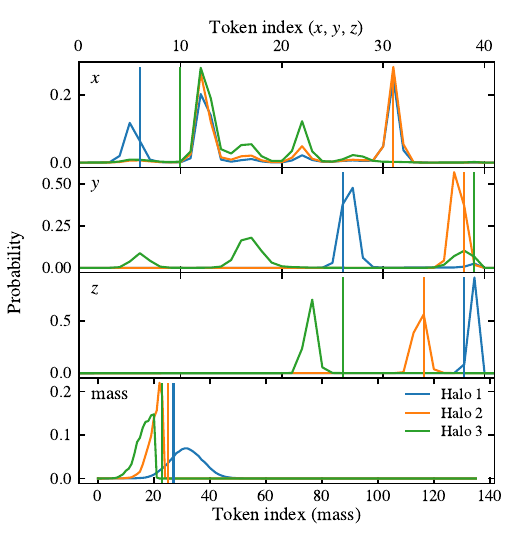}
  \caption{Predicted token probabilities vary smoothly across neighbouring tokens, and the $x$ position, generated first for each halo, can be multimodal. The panels show the predicted distributions for the position and mass of the first three haloes in a sub-box (Halo 1: blue, Halo 2: orange, Halo 3: green); vertical solid lines mark the ground truth.}
    \label{fig:token_prob_xyzm}
\end{figure}

We further examine the learned token embeddings and token-level predictions of the emulator in Appendix~\ref{app:interpebility}. The learned ViT positional embeddings recover the three-dimensional spatial arrangement of the input patches, while the transformer value embeddings exhibit structured similarities among neighbouring tokens, indicating that the model preserves the underlying continuity of the discretized halo properties. The predicted token probabilities likewise vary smoothly across neighbouring values rather than concentrating on a single token, providing a continuous representation of predictive uncertainty, as shown in Fig.~\ref{fig:token_prob_xyzm}. We also find that the predicted halo $x$-positions can exhibit multimodal distributions, as $x$ is the first property generated for each halo and is therefore the most degenerate and difficult to localize. Subsequent properties benefit from conditioning on the previously generated tokens, leading to more localized predictions.

\floatplacement{figure}{!b}
\floatplacement{figure}{htbp}

\section{Discussion and conclusion}
\label{sec:discussion}
We develop a transformer-based emulator that maps low-resolution dark matter fields from computationally efficient PM simulations to high-resolution halo catalogues, predicting the 3D positions, velocities, masses, and concentrations of individual haloes. The emulator reproduces halo and galaxy clustering across a broad range of cosmological and HOD parameters. Halo power spectrum monopole residuals remain within 5~per cent up to $k=0.6\,h\,\mathrm{Mpc}^{-1}$ for $\Omega_{\mathrm{m}}\gtrsim0.2$, while higher multipoles and the halo bispectrum show discrepancies generally comparable to cosmic variance. Emulator-trained inference recovers $\Omega_{\mathrm{m}}$ and $\sigma_8$ from held-out Quijote catalogues without measurable additional bias, although including WST requires a narrower cosmological parameter range. By operating at the halo level, our framework provides a flexible foundation for forward modelling a broad range of large-scale structure observables, since haloes serve as the building blocks of galaxies and can be further connected to observables such as the post-reionization 21~cm intensity mapping and thermal Sunyaev-Zel'dovich effect.

The interpretability analysis provides insight into how the transformer represents the relationships between haloes and their surrounding matter field. Self-attention highlights correlations within and between haloes, while cross-attention emphasizes dense regions and broadens for later, less massive haloes. Learned positional and value embeddings reflect spatial structure and continuity, and token probabilities capture uncertainty, including multimodal position predictions.

Generating a $(1\,h^{-1}\,\mathrm{Gpc})^3$ halo catalogue takes about 5~min on a single GPU, compared with approximately 5,000 CPU core-hours for the corresponding $N$-body run. For a $(3\,h^{-1}\,\mathrm{Gpc})^3$ box, preparing the input fields and generating the catalogue take 6 and 12~min, respectively, on eight GPUs, compared with about 150,000 CPU core-hours for the $N$-body run. The halo power spectrum monopole retains comparable accuracy at both volumes. These savings make SBI with high-resolution halo catalogues more affordable at survey-scale volumes. 

Several extensions could broaden the applicability and improve the accuracy of this framework. Conditioning the emulator on redshift and training on multiple simulation snapshots would enable catalogue generation across cosmic time and constructing mock light cones. Extending the model to lower halo masses would require higher-resolution training simulations and input fields that retain more small-scale information, enabling applications to galaxy samples hosted by less massive haloes. Generalization beyond \(\Lambda\)CDM could incorporate additional parameters, such as the dark energy equation of state. Finally, reinforcement learning could provide a means of fine-tuning the pretrained emulator using rewards based on discrepancies in halo abundance and clustering statistics, potentially reducing the trade-off between low-mass halo abundance and small-scale clustering accuracy.

\section*{Acknowledgements}
We thank Ce Sui for valuable discussions and Anshuman Acharya for helpful comments on the manuscript. This work is supported by the Simons Collaboration on `Learning the Universe'. Y.Z. acknowledges support from Tsinghua University during the visit to Johns Hopkins University. M.H. is supported by the Ashvin B. Chhabra and Daniela Bonafede-Chhabra Membership, the Ambrose Monell Foundation, and the IBM Einstein Fellowship. The authors used Anthropic’s Claude Code and OpenAI’s ChatGPT to assist with implementing code, refining figures, and polishing the manuscript. The authors reviewed all AI-assisted work and take full responsibility for the content of the manuscript. This work was supported in part by a grant of access to OpenAl models through the ChatGPT for Academic Researchers program.

\flushbottom
\section*{Data Availability}
The Quijote halo catalogues used in this work~\citep{2020ApJS..250....2V} are publicly available via the \href{https://quijote-simulations.readthedocs.io/en/latest/access.html}{Quijote data portal}. The code for generating the input dark matter fields, preparing the training data, training the model, generating halo catalogues and reproducing our analyses is available at \url{https://github.com/yaozhang1206/GOTHAM_Cosmology}. Owing to their large volume, the processed training data are not included in the repository but can be regenerated using the supplied scripts. The model weights are publicly available on Zenodo (\href{https://doi.org/10.5281/zenodo.25263171}{doi:10.5281/zenodo.25263171}).

\bibliographystyle{mnras}
\bibliography{new}

\appendix
\ifwebversion
  \counterwithin*{figure}{section}
  \renewcommand{\thefigure}{\thesection\arabic{figure}}
\fi
\section{Multi-GPU implementation of DISCO-DJ}
\label{app:multigpu}

To scale DISCO-DJ beyond a single GPU, we distribute both the particles and the PM grid across devices with JAX's sharding: each GPU owns a contiguous block of the Lagrangian particle lattice, and particles are never reassigned between GPUs but are identified by their Lagrangian index plus a displacement. For mass assignment, each GPU deposits its particles on to its local mesh padded with a ghost zone; the ghost cells are exchanged with the neighbouring GPUs and added to their interiors, and for force interpolation the ghost zone is filled with the neighbours' force field, so the ghost-zone width must exceed the largest particle displacement, which we verify at every step. The Poisson solve, force calculation and 2LPT initial conditions use distributed fast Fourier transforms (FFTs), and the force components and mass-assignment stencil are evaluated sequentially to reduce peak memory.

In a $512^3$-particle test on two GPUs, the multi-GPU particle displacements agree with the single-GPU code to a relative rms difference $\sqrt{\langle|\boldsymbol{\psi}_{\rm multi}-\boldsymbol{\psi}_{\rm single}|^2\rangle/\langle|\boldsymbol{\psi}_{\rm single}|^2\rangle}\approx10^{-4}$ at $z=0$, and the matter power spectra agree to better than $10^{-4}$ below the Nyquist frequency, with a cross-correlation coefficient $1-r<3\times10^{-7}$.

\section{Halo Bispectrum}
\begin{figure*}
    \centering
    \capstart
    \webfigure{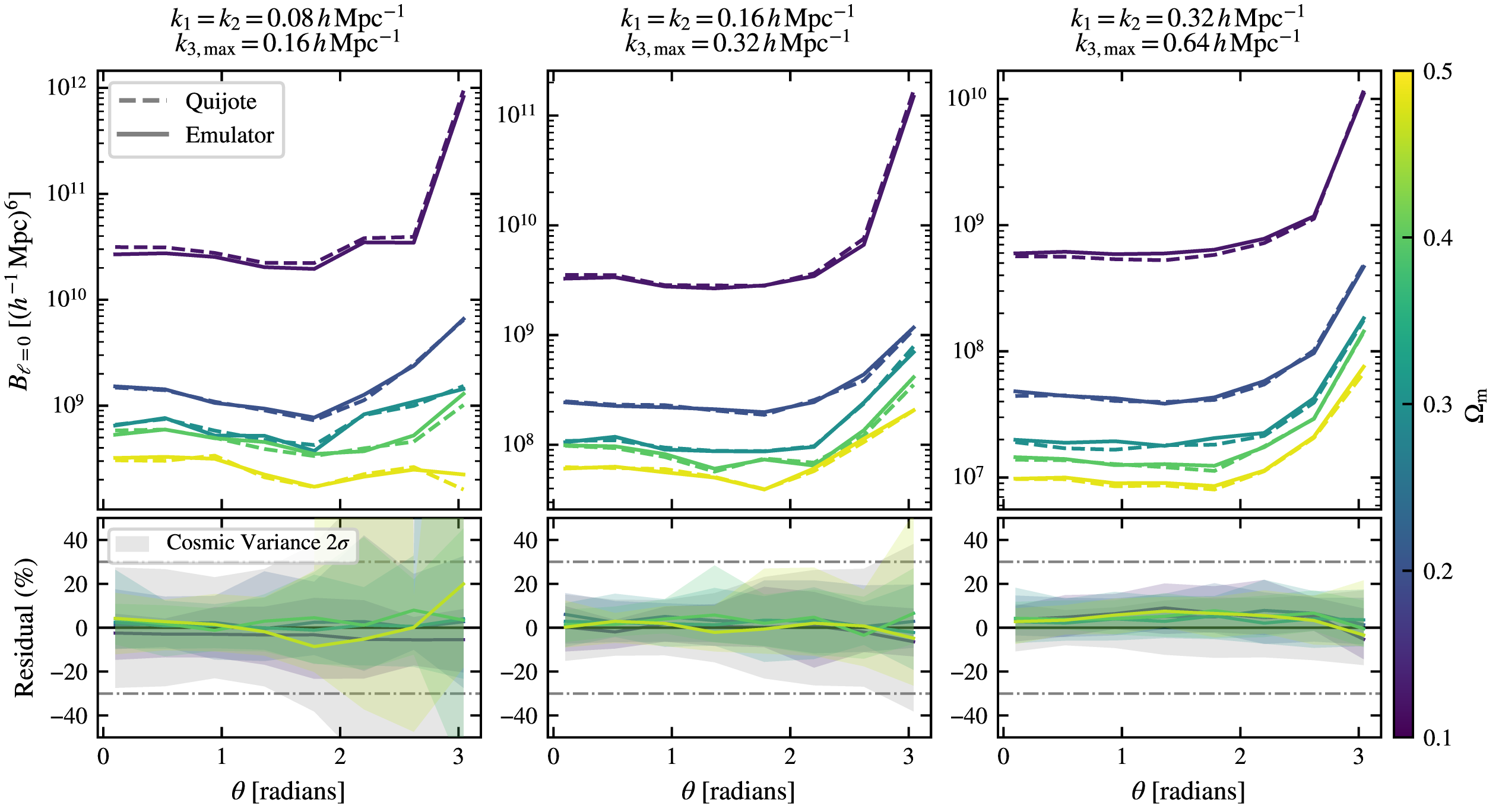}
        {\includegraphics[width=1.45\linewidth]{WebFigures/figB1.png}}
        {\includegraphics[width=0.92\textwidth]{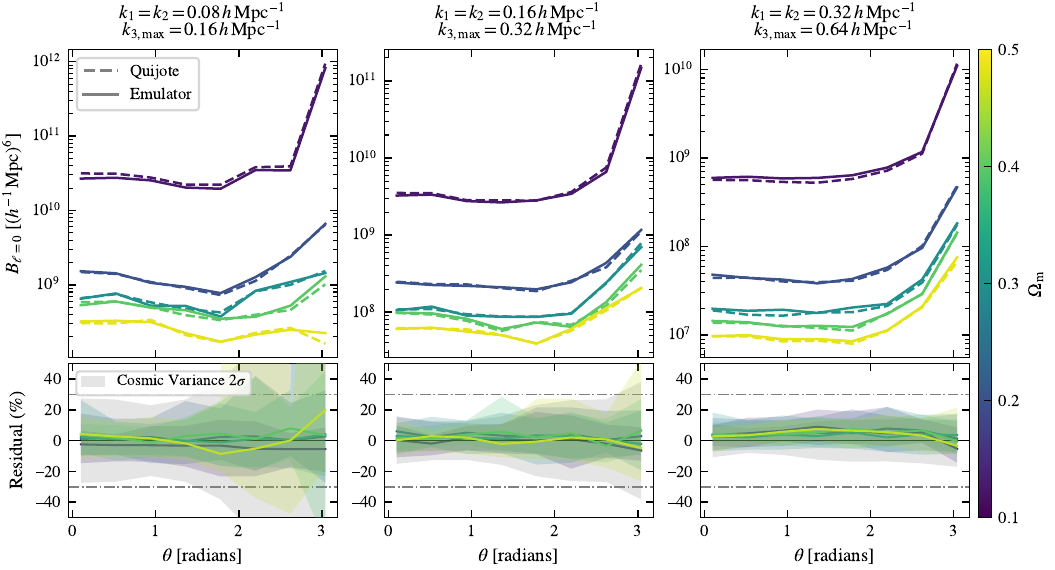}}
    \caption{The emulator reproduces the Quijote redshift-space halo bispectrum of isosceles triangles with residuals generally within 30~per cent, comparable to the cosmic variance. Coloured lines and shaded regions follow the conventions of Fig.~\ref{fig:halo_pk}. In the lower panels, the grey dot-dashed lines mark the $\pm30\,\text{per cent}$ residual levels.}
    \label{fig:halo_bk}
\end{figure*}

Fig.~\ref{fig:halo_bk} shows the redshift-space bispectrum of isosceles triangles measured from the halo catalogues generated by the emulator and from Quijote. The emulator reproduces the Quijote bispectrum with residuals generally within $30\,\text{per cent}$, at a level comparable to the cosmic variance. This agreement indicates that the emulator captures the higher-order clustering statistics of the halo catalogues in redshift space.

\section{Learned representations and token-level predictions}
\label{app:interpebility}
\subsection{DM fields spatial arrangement}

\begin{figure*}
\ifwebversion\else
\begin{minipage}[t]{\columnwidth}
    \vspace{0pt}
\fi
    \centering
    \capstart
    \webfigure{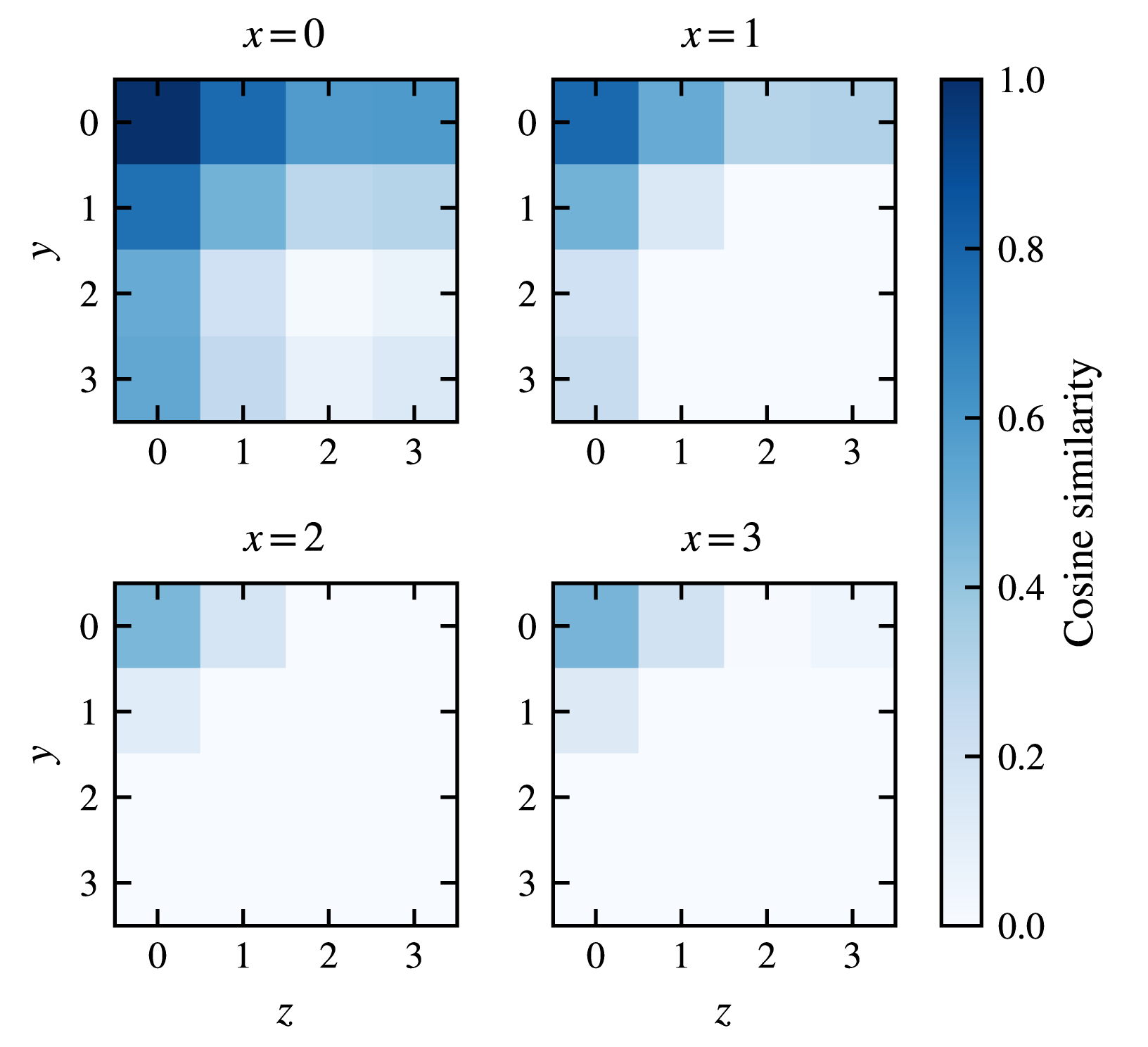}
        {\includegraphics[width=\linewidth]{WebFigures/figC1.png}}
        {\includegraphics[width=0.90\linewidth]{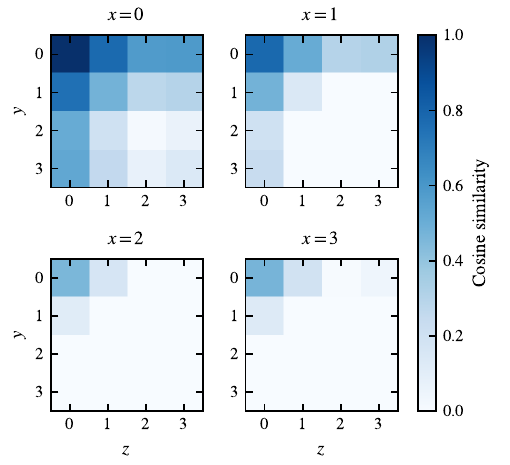}}
  \caption{The learned ViT positional embeddings recover the three-dimensional arrangement of the input patches: cosine similarity to the reference patch at $(x,y,z)=(0,0,0)$ falls smoothly with distance along all three axes. Similarities are shown for all patches in the $4\times4\times4$ ViT patch grid, as $x$-slices over the $(y,z)$ plane.}

    \label{fig:pos_embedding}
\ifwebversion
\end{figure*}

Fig.~\ref{fig:pos_embedding} shows the cosine similarity between the learned positional embedding of the reference patch at grid location $(x,y,z)=(0,0,0)$ and the positional embeddings of all other patches in the $4\times4\times4$ ViT patch grid, shown as four $x$-slices spanning the $(y,z)$ plane. The similarity decreases smoothly along each of the $x$, $y$, and $z$ directions as the corresponding coordinate distance from the origin grows, with no preferred axis. The encoder's positional embeddings have therefore learned the three-dimensional relative spatial arrangement of the input patches, rather than treating the 64 patches as an unordered set: patches that are nearby in the original density field remain close in embedding space, while spatially distant patches become increasingly dissimilar. 

\subsection{Value embeddings}

\begin{figure*}
\else
\end{minipage}\hfill
\begin{minipage}[t]{\columnwidth}
    \vspace{0pt}
\fi
    \centering
    \capstart
    \webfigure{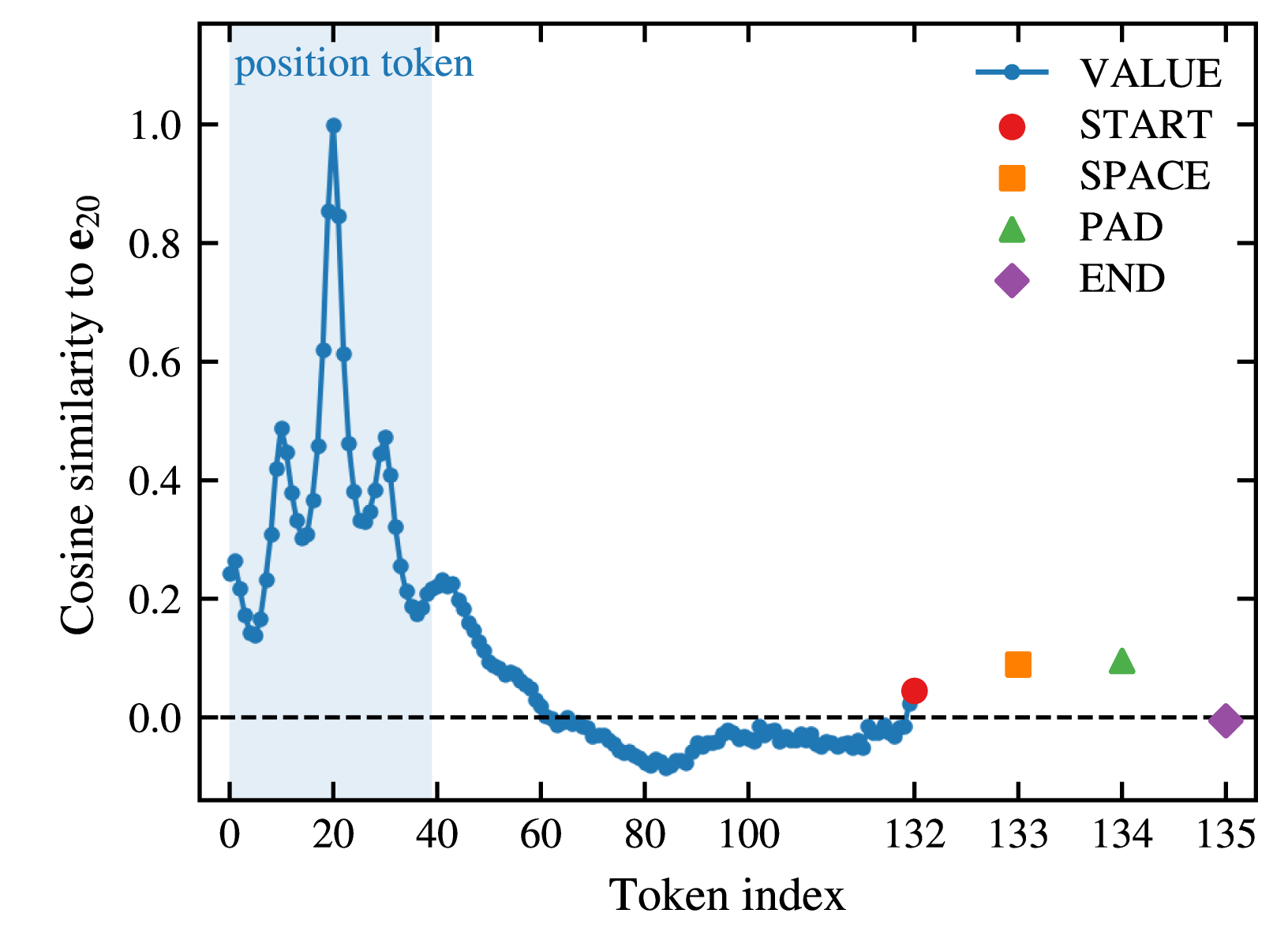}
        {\includegraphics[width=\linewidth]{WebFigures/figC2.png}}
        {\includegraphics[width=\linewidth]{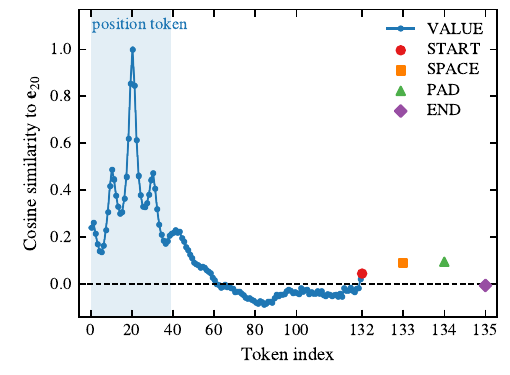}}
  \caption{Learned value-token embeddings vary smoothly, though not monotonically, with token index, so the model recovers the ordering of the discretized halo properties. The curve shows cosine similarity relative to token 20; the blue shaded region marks the position-token range 0--39, while tokens 0--131 discretize the other continuous halo properties. The final four tokens are the special <\texttt{START}>, <\texttt{SPACE}>, <\texttt{PAD}>, and <\texttt{END}> tokens.}
    \label{fig:wte_similarity}
\ifwebversion\else
\end{minipage}
\fi
\end{figure*}

Fig.~\ref{fig:wte_similarity} shows the cosine similarity between each learned value embedding and the embedding associated with token 20. Although the emulator is trained with a discrete next-token classification objective, the learned embeddings exhibit a clear structured dependence on numerical value: nearby tokens tend to have similar representations, while the similarity evolves smoothly as the token index moves away from the reference. The model has therefore recovered the ordinal and underlying continuous nature of the discretized halo properties rather than treating the bins as unrelated categorical classes. The similarity is not strictly monotonic but displays pronounced oscillations. Such behaviour may arise naturally from representation of continuous values in a high-dimensional embedding space, where numerical variation is encoded through multiple latent directions or effective frequencies. Analogous oscillatory similarity patterns occur in rotary positional representations, for which the embedding varies continuously with position even though its similarity to a fixed reference oscillates with separation. The learned value embeddings may therefore encode continuity through a richer geometry than a simple one-dimensional monotonic ordering.


\begin{figure*}
    \centering
    \capstart
    \includegraphics[width=0.89\textwidth]{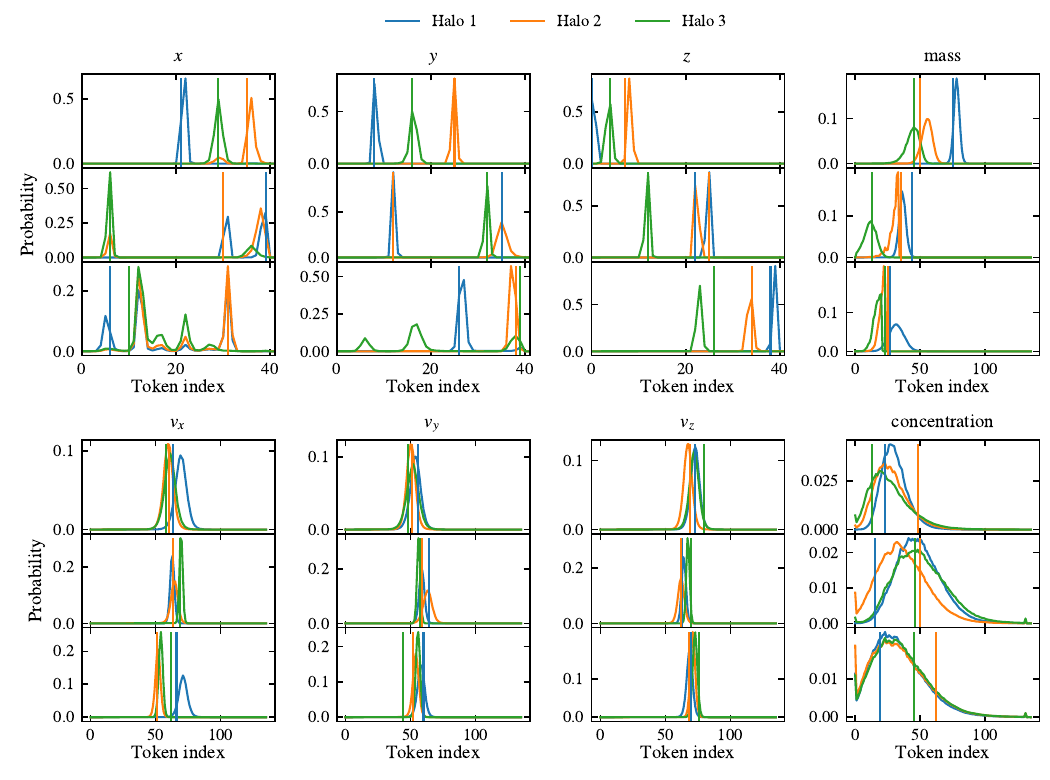}
    \caption{Predicted token probabilities spread smoothly over neighbouring tokens rather than concentrating on one, and only the $x$ position, generated first for each halo, is frequently multimodal. The panels show the predicted distributions for the eight properties of the first three haloes (Halo 1: blue, Halo 2: orange, Halo 3: green); each row of a panel is a different sub-box, and vertical solid lines mark the ground truth.}
    \label{fig:token_prob}
\end{figure*}

\subsection{Continuous predicted probabilities}

Fig.~\ref{fig:token_prob} shows the predicted probability distributions over token index for eight properties of the first three haloes in three sub-boxes (rows), with vertical solid lines marking the ground-truth token. Although each property is discretized into a finite vocabulary and predicted via classification, the resulting probability is not confined to a single token but spreads smoothly over a range of neighbouring indices; this reflects the fact that each token corresponds to a continuous physical value through the continuous value embedding as described before, and the model's uncertainty is naturally expressed as a continuous-looking distribution rather than a sharp, one-hot classification output. A further notable feature is that the predicted probability of the $x$ position is frequently multi-modal, as seen in the second and third rows of the first panel, whereas such multi-modality is rare for the remaining seven properties. The multimodality follows directly from the autoregressive prediction order: $x$ is the first property generated for each halo, making it intrinsically the most degenerate and difficult quantity to localize, while later properties benefit from conditioning on the already-sampled tokens and hence yield unimodal posteriors. The second sub-box also shows that the relative order of the predicted peaks for Halo 1 and Halo 2 can swap compared to the ground truth, i.e., the emulator occasionally exchanges haloes within a sub-box, given that haloes are otherwise unlabelled beyond their ordering. Finally, in the mass panel the predicted peaks are, in most sub-boxes, ordered consistently for Halo 1, Halo 2, and Halo 3, matching the descending-mass convention used to order haloes in the training data; this indicates that the model has correctly internalized this ordering prior.

\bsp
\label{lastpage}
\end{document}